\documentclass[10pt,journal]{IEEEtran}
\usepackage{amssymb}
\usepackage{amsmath}
\usepackage{cite}
\usepackage{microtype}
\usepackage{url}
\usepackage{graphicx}
\usepackage{placeins}
\usepackage{needspace}
\usepackage{subfigure}
\usepackage{fancyhdr}
\usepackage{mdwmath}
\usepackage{mdwtab}
\usepackage{amsthm}
\usepackage{setspace}
\usepackage{xcolor}
\usepackage{booktabs,tabularx,array,makecell,pifont}
\newcommand{\cmark}{\ding{52}}

\definecolor{bodytextblack}{RGB}{0,0,0}
\newcommand{\bodytextformat}[1]{{\color{bodytextblack}#1}}

\newenvironment{bodytextblock}{\begingroup\color{bodytextblack}\ignorespaces}{\endgroup}
\newenvironment{bodytextinline}{\begingroup\color{bodytextblack}\ignorespaces}{\endgroup}
\usepackage{algorithm}
\usepackage{algorithmic}
\usepackage{pdfpages}
\usepackage{mathtools}
\usepackage{epstopdf}

\usepackage{bm}
\newtheorem{lemma}{Lemma}

\renewcommand{\arraystretch}{0.92}

\graphicspath{{fig/}{../fig/}}
\begin{document}

\title{Hybrid Beamforming and Trajectory Design for Multi-static ISAC in Low-Altitude Cell-Free Networks}

\author{
        {Chen~Chaoran},~\IEEEmembership{Graduate Student Member,~IEEE,}
        {Pan~Zhiwen},~\IEEEmembership{Member,~IEEE,}
        {Liu~Nan,~\IEEEmembership{Member,~IEEE}}

\thanks{\bodytextformat{A preliminary conference version of this work has been submitted, and an earlier preprint is available on arXiv~\cite{chen2026joint}.
The present manuscript extends the preliminary work by considering max-min fairness in addition to weighted sum-rate maximization, developing a unified framework for the two design objectives, and systematically evaluating their performance.}}
\thanks{Chen~Chaoran, Pan~Zhiwen, and Liu~Nan are with the
National Mobile Communications Research Laboratory, Southeast
University, Nanjing 210096, China
(e-mail: chenchaoran@seu.edu.cn; pzw@seu.edu.cn;
nanliu@seu.edu.cn).
Pan~Zhiwen is also with the Purple Mountain Laboratories,
Nanjing 211100, China, and with the National Key Laboratory
of Advanced Communication Networks, Shijiazhuang, Hebei, China.
(Corresponding author: Pan~Zhiwen.)}
\thanks{This work was supported by the fund of the National Key Laboratory of Advanced Communication Networks under Grant FWX26641X001, for which the authors wish to express their gratitude.}
}

\maketitle

\begin{abstract}
Motivated by low-altitude vehicular and emergency networking scenarios where fixed terrestrial infrastructure may suffer from blockage, sparse deployment, or temporary malfunction, this paper investigates a cell-free integrated sensing and communication (ISAC) network supported by multiple unmanned aerial vehicles (UAVs). 
Transmit UAVs jointly provide downlink communication services to ground users and sense a target, while spatially separated receive UAVs collect target echoes for cooperative multi-static sensing under central processing unit coordination. 
To account for the size, weight, and power limitations of aerial platforms, hybrid analog-digital beamforming with limited radio-frequency (RF) chains and continuous/discrete phase shifters is employed at the transmit UAVs. 
Weighted sum-rate (WSR) and max-min fairness (MMF) maximization problems are formulated by jointly optimizing digital beamformers, analog phase shifters, and UAV trajectories under transmit power budgets, sensing signal-to-noise ratio (SNR) requirements, phase shifter constraints, mobility constraints, collision-avoidance constraints, and flight-region constraints. 
To solve the resulting coupled non-convex problems, penalty dual decomposition (PDD)-based algorithms are developed by introducing auxiliary variables that decouple trajectory-dependent communication channels, hybrid beamforming products, and multi-static sensing constraints. 
Efficient block updates are derived for the hybrid beamformers, auxiliary variables, and UAV trajectories. 
Simulation results show that the proposed hybrid designs approach the fully digital benchmark under the considered settings while requiring fewer RF chains, and outperform representative baselines.
\end{abstract}

\begin{IEEEkeywords}
Low-altitude aerial networks, cell-free ISAC, hybrid analog-digital beamforming, multi-static target sensing, UAV trajectory optimization.
\end{IEEEkeywords}

\section{Introduction}
\vspace{-0.08cm}

Recent advances toward 6G have motivated wireless networks to support sensing capabilities in addition to conventional communication services, with representative applications including unmanned aerial vehicle (UAV) navigation, autonomous driving, and environmental monitoring~\cite{9737357,8869705}.
Integrated sensing and communication (ISAC) addresses this requirement, since it simultaneously supports data transmission and target sensing within a unified system architecture~\cite{9606831}.
In contrast to conventional architectures where communication and sensing modules are developed independently, ISAC integrates the two functions within a transmission framework. As a result, the same waveforms, spectral resources, and hardware platform can be reused for information delivery and target sensing, which improves resource utilization and helps coordinate the tradeoff between communication quality and sensing accuracy~\cite{9201513,li2026pinching,9705498}.

Conventional cellular ISAC usually assigns each user or target to a particular base station (BS) or access point (AP).
Such architectures may suffer from inter-cell interference, cell-edge performance degradation, and frequent association switching as users or targets move across cell boundaries~\cite{10437290}.
Cell-free ISAC has therefore been proposed to remove cell boundaries by allowing distributed BSs or APs to cooperatively provide communication and sensing services~\cite{10571110}.
Through coordinated transmission and reception, cell-free ISAC can improve user rates, suppress inter-cell interference, and enhance sensing accuracy~\cite{10742291,10494224}.
In addition, multi-static sensing further benefits cell-free ISAC by exploiting spatially separated transmitters and receivers to observe targets from multiple viewpoints, thereby improving sensing diversity and robustness compared with conventional mono-static sensing~\cite{11021440,11028051}.

Fixed terrestrial deployments may be limited by blockage, terrain, and sparse infrastructure. UAVs can adapt their positions to improve line-of-sight (LoS) links and respond to changes in communication and sensing requirements~\cite{10529184,7470933,10602493}. Joint trajectory design can also improve links to weak users and the geometry of multi-static sensing~\cite{10098686,10004900,11028051}. Multiple UAVs further enable cooperative downlink transmission and sensing from different viewpoints~\cite{10622699}.

\begin{bodytextinline}
Despite these benefits, UAV payloads are subject to stringent size,
weight, and power (SWaP) constraints.
As discussed by Lyu et al.~\cite{TVTrevLyu2026}, sharing spectrum
and hardware between sensing and communication helps improve
resource utilization in low-altitude systems.
However, even with shared sensing and communication hardware,
fully digital (FD) beamforming requires a dedicated radio-frequency
(RF) chain for each antenna, resulting in high hardware complexity
and power consumption~\cite{7470933,8332507}.
Hybrid analog--digital beamforming therefore offers a practical
alternative by using fewer RF chains to drive the antenna
array~\cite{10839437,8332507}.
\end{bodytextinline}

\subsection{Prior Works}\label{sec:prior}
\vspace{-0.1cm}

\begin{bodytextblock}
ISAC with fixed terrestrial BSs or APs has been studied under both fully digital and hybrid beamforming architectures.
For terrestrial cell-free ISAC, Demirhan and Alkhateeb~\cite{10742291} jointly design fully digital communication and sensing beamformers for multi-static sensing.
Under hybrid beamforming architectures, Wang et al.~\cite{11363235} maximize the weighted sum rate in a cooperative cell-free ISAC network under radar beampattern constraints, while Du et al.~\cite{TVTrevDu2025} develop a graph-based hybrid beamforming framework for distributed cooperative communication and sensing.
Beyond cell-free joint transmission, Mao et al.~\cite{11026097} maximize the spectral efficiency of a bistatic ISAC system under a position error bound constraint, whereas Yuan et al.~\cite{11080236} consider both sensing-centric and communication-centric hybrid beamforming for multi-static cooperative localization with one transmitting AP and multiple receiving APs.
Zhang et al.~\cite{11190074} further study joint fronthaul compression and beamforming in networked ISAC, with total transmit power minimization under communication and sensing signal-to-interference-plus-noise ratio (SINR) requirements.
Although these studies consider different cooperative architectures and sensing objectives, their terrestrial BSs or APs cannot adapt the communication channels and sensing geometry through mobility.
This limitation motivates the joint design of hybrid beamforming and UAV trajectories in aerial ISAC networks.
\end{bodytextblock}

A number of existing UAV-assisted ISAC studies have considered single-UAV platforms, where UAV mobility and resource allocation are optimized to balance communication and sensing performance. 
The work in~\cite{10529184} adjusted the UAV flight path to enhance the communication rate and reduce the target-localization Cram\'{e}r-Rao lower bound (CRLB). 
Liu et al.~\cite{10410213} studied a UAV-ISAC scenario for Internet-of-Things (IoT) networks, where a single UAV serves ground IoT devices, performs sensing, and forwards the collected sensing data to a data center.
In that work, task scheduling, transmit power allocation, and three-dimensional flight control were jointly designed to maximize the radar estimation rate subject to communication-rate requirements. 
Other UAV-ISAC studies have focused on energy efficiency and physical-layer security, where He et al.~\cite{11129138} jointly optimized beamforming and UAV trajectory for energy efficient operation, and~\cite{10566041} coordinated user scheduling, transmit power, and trajectory planning for secure transmission with multiple eavesdroppers.
\begin{bodytextinline}
Agrawal et al.~\cite{TVTrevAgrawal2026} study UAV-enabled near-field ISAC and jointly optimize the UAV trajectory and hybrid beamformers using deep reinforcement learning.
Their design minimizes the CRLB for target estimation and total power consumption under user quality of service and UAV energy constraints.
\end{bodytextinline}
These studies show that UAV mobility, when optimized together with wireless resources, can effectively improve ISAC performance. 
Nevertheless, single-UAV architectures are limited in coverage and spatial diversity, which restricts their ability to support cooperative communication and multi-view sensing.

To overcome the coverage and diversity limitations of single-UAV systems, multi-UAV cooperative and cell-free UAV-ISAC architectures have been investigated. 
In~\cite{10602493}, Zhang et al. considered a multi-UAV ISAC architecture and jointly optimized UAV trajectories, user association, and transmit beamforming to improve communication-rate and sensing beampattern performance. 
However, the communication service still relies on user-UAV association rather than cell-free joint transmission. 
In~\cite{10329470}, Pan et al. developed an orthogonal frequency-division multiple access (OFDMA)-enabled cooperative UAV-ISAC design, where multiple UAVs transmit ISAC waveforms for target localization and maintain links with ground BSs for data uploading and control signaling. 
Nevertheless, the communication service focuses on UAV-to-BS data uploading, instead of cooperative downlink transmission from distributed UAVs to ground users. 
In a cell-free UAV-ISAC setting, Flores et al.~\cite{10622699} considered a multi-static sensing architecture supported by UAV-mounted BSs and jointly optimized beamformers and UAV locations. 
This work verifies the benefit of cell-free multi-static cooperation, but mainly focuses on static placement and does not capture trajectory-dependent channel variations or hybrid beamforming. 
Recently, Zhong et al.~\cite{11028051} incorporated extended Kalman filter (EKF)-based user tracking and jointly designed UAV trajectories and FD beamforming in cell-free UAV-ISAC. 
Although trajectory optimization is considered, this work does not address limited-RF-chain hybrid beamforming or cooperative multi-static sensing with separated transmitting (Tx) and receiving (Rx) UAVs.

\subsection{Motivations and Contributions}\label{sec:contributions}

\begin{table*}[!t]
\centering
\caption{\bodytextformat{Comparison of this work with related ISAC studies.}}
\label{tab:related_comparison}
\begingroup
\color{black}
\fontsize{6.5}{7.2}\selectfont
\setlength{\tabcolsep}{1.0pt}
\renewcommand{\arraystretch}{1.20}

\begin{tabularx}{\linewidth}{
@{}>{\raggedright\arraybackslash}p{0.155\linewidth}
*{11}{>{\centering\arraybackslash}X}@{}
}
\hline
 & \makecell{\textbf{This}\\\textbf{work}}
 & \cite{10742291}
 & \cite{11363235}
 & \cite{11080236}
 & \cite{11028051}
 & \cite{10622699}
 & \cite{11190074}
 & \cite{11026097}
 & \cite{TVTrevAgrawal2026}
 & \cite{TVTrevLyu2023}
 & \cite{TVTrevLi2024} \\ \hline\hline

UAV transmitters
 & \cmark &  &  &  & \cmark & \cmark &  &  & \cmark & \cmark & \cmark \\ \hline

\makecell[l]{Cell-free joint\\transmission}
 & \cmark & \cmark & \cmark &  & \cmark & \cmark &  &  &  &  &  \\ \hline

\makecell[l]{Multistatic\\sensing}
 & \cmark & \cmark & \cmark & \cmark &  & \cmark & \cmark &  &  &  &  \\ \hline

\makecell[l]{Hybrid\\beamforming}
 & \cmark &  & \cmark & \cmark &  &  &  & \cmark & \cmark &  &  \\ \hline

\makecell[l]{Trajectory\\optimization}
 & \cmark &  &  &  & \cmark &  &  &  & \cmark & \cmark &  \\ \hline

\makecell[l]{Design\\objective}
 & \makecell{\textbf{WSR,}\\\textbf{MMF}}
 & \makecell{Sensing SNR}
 & WSR
 & \makecell{SPEB,\\sum rate}
 & Sum rate
 & \makecell{Sensing\\SINR}
 & \makecell{Transmit\\power}
 & \makecell{Spectral\\efficiency}
 & \makecell{CRLB,\\power}
 & WSR
 & MMF \\ \hline

\end{tabularx}

\par\smallskip
\noindent\parbox{\linewidth}{\scriptsize
\cmark: considered.
WSR: weighted sum rate; MMF: max--min fairness;
SPEB: squared position error bound;
CRLB: Cram\'er--Rao lower bound.}
\endgroup
\end{table*}

\begin{bodytextblock}
Cell-free ISAC enables distributed nodes to jointly serve ground users and perform cooperative sensing~\cite{10742291,11190074}.
Extending this architecture to low-altitude UAV networks enables flexible deployment for temporary vehicle-to-everything (V2X) coverage, traffic monitoring, and disaster-area communication, where fixed infrastructure may suffer from blockage, sparse deployment, or temporary failure~\cite{10529184}.
Dedicated Rx UAVs separate echo reception from downlink transmission, avoiding the need for simultaneous transmission and reception on the same UAV and the associated on-board self-interference cancellation~\cite{10622699,11026097,11080236}.
Their spatial distribution also provides multiple observation locations for cooperative multi-static sensing.
Meanwhile, implementing fully digital arrays on UAVs requires a dedicated RF chain for each antenna, imposing considerable hardware and circuit power demands.
Hybrid analog--digital beamforming offers a practical alternative by supporting multi-antenna transmission with fewer RF chains~\cite{11026097}.

Although recent studies have investigated subsets of these design aspects, jointly designing UAV trajectories and hybrid beamformers for cell-free multi-static ISAC introduces additional challenges.
First, each user's desired signal and multi-user interference depend on transmissions from multiple Tx UAVs, coupling their trajectories and beamformers.
Second, communication and sensing share the same analog beamformer at each Tx UAV, subject to limited RF chains and phase-shifter constraints.
Third, the multi-static sensing SNR constraint involves products of trajectory-dependent sensing responses and the analog and digital beamformers, coupling the trajectories of both Tx and Rx UAVs with the beamformers.
Mobility constraints further couple UAV positions across time slots and among UAVs.
These couplings lead to a nonconvex joint design problem. The related formulations discussed above do not jointly optimize Tx/Rx UAV trajectories and hybrid beamformers under the considered multi-static sensing constraint.

Motivated by these challenges, this paper studies joint trajectory and hybrid beamforming design for a low-altitude cell-free multi-static UAV-ISAC network.
Both throughput and user fairness are considered, since maximizing the sum rate alone does not ensure a high minimum user rate.
A comparison with previous works is provided in Table~\ref{tab:related_comparison}.
The main contributions are summarized as follows:

\begin{itemize}
\setlength{\itemsep}{-0.03cm}
\setlength{\parsep}{0pt}

\item
We formulate weighted sum-rate (WSR) maximization and max-min
fairness (MMF) problems for joint trajectory and hybrid beamforming
design in a low-altitude cell-free multi-static UAV-ISAC network.
The Tx UAVs use hybrid beamforming for communication and sensing, while dedicated Rx UAVs collect the target echoes.
The beamformers and the trajectories of all Tx and Rx UAVs are jointly optimized under limited RF chains, continuous or discrete phase-shifter constraints, transmit-power and sensing-SNR requirements, and UAV mobility, collision-avoidance, and flight-region constraints.

\item
For the WSR problem, we introduce auxiliary variables to handle
the coupling between UAV trajectories and hybrid beamformers,
as well as the products of the analog and digital beamformers.
We reformulate the communication objective and the transmit-power
and multi-static sensing constraints into a form suitable for
the penalty dual decomposition (PDD) method.
Based on this reformulation, we develop an iterative algorithm
for jointly optimizing the hybrid beamformers and the trajectories
of both Tx and Rx UAVs, with corresponding analog beamformer
updates for continuous and discrete phase shifters.

\item
The WSR algorithm cannot be directly applied to the non-convex,
non-smooth MMF problem because of its minimum-rate objective.
To address this issue, we extend the proposed transformation
and decomposition by introducing user-rate auxiliary variables
to reformulate the MMF problem.
We then develop a PDD-based algorithm for joint hybrid beamforming
and Tx/Rx UAV trajectory optimization, which accommodates both
continuous and discrete phase shifters.
The algorithm retains the main update steps of the WSR design,
allowing throughput maximization and user fairness to be addressed
within the same framework.

\item
We analyze the convergence behavior of the proposed WSR and
MMF algorithms for both continuous and discrete phase shifters
and evaluate their performance through simulations.
The results demonstrate that the proposed joint designs
outperform the considered baselines while satisfying the
sensing SNR requirements.
Furthermore, despite using fewer RF chains, the proposed
hybrid beamforming schemes achieve communication performance
close to that of the fully digital (FD) benchmark in the
tested scenarios.

\end{itemize}

\end{bodytextblock}
\textit{Notation:} Bold lower and upper case letters denote vectors and matrices, respectively. 
Superscripts $T$, $H$, $*$, and $\dagger$ denote transpose, Hermitian transpose, complex conjugate, and pseudo-inverse. 
The norms $\|\cdot\|_2$, $\|\cdot\|_{\infty}$, and $\|\cdot\|_F$ denote the Euclidean, infinity, and Frobenius norms. 
Operators $\operatorname{Tr}(\cdot)$, $\operatorname{diag}(\cdot)$, $\mathbb{E}[\cdot]$, $\Re\{\cdot\}$, and $\angle(\cdot)$ denote trace, diagonalization, expectation, real part, and phase. 
For a set $\mathcal A$, $|\mathcal A|$ denotes its cardinality, while $|a|$ denotes the modulus of scalar $a$. 
$\mathbf I_N$ is the $N$-dimensional identity matrix.
For matrices of the same size, $\langle\mathbf X,\mathbf Y\rangle=\operatorname{Tr}(\mathbf X^H\mathbf Y)$.

\vspace{-0.1cm}
\section{System Model}\label{sec:system}
\vspace{-0.1cm}

\begin{figure}[!ht]
    \centering
    \includegraphics[width=2.35in]{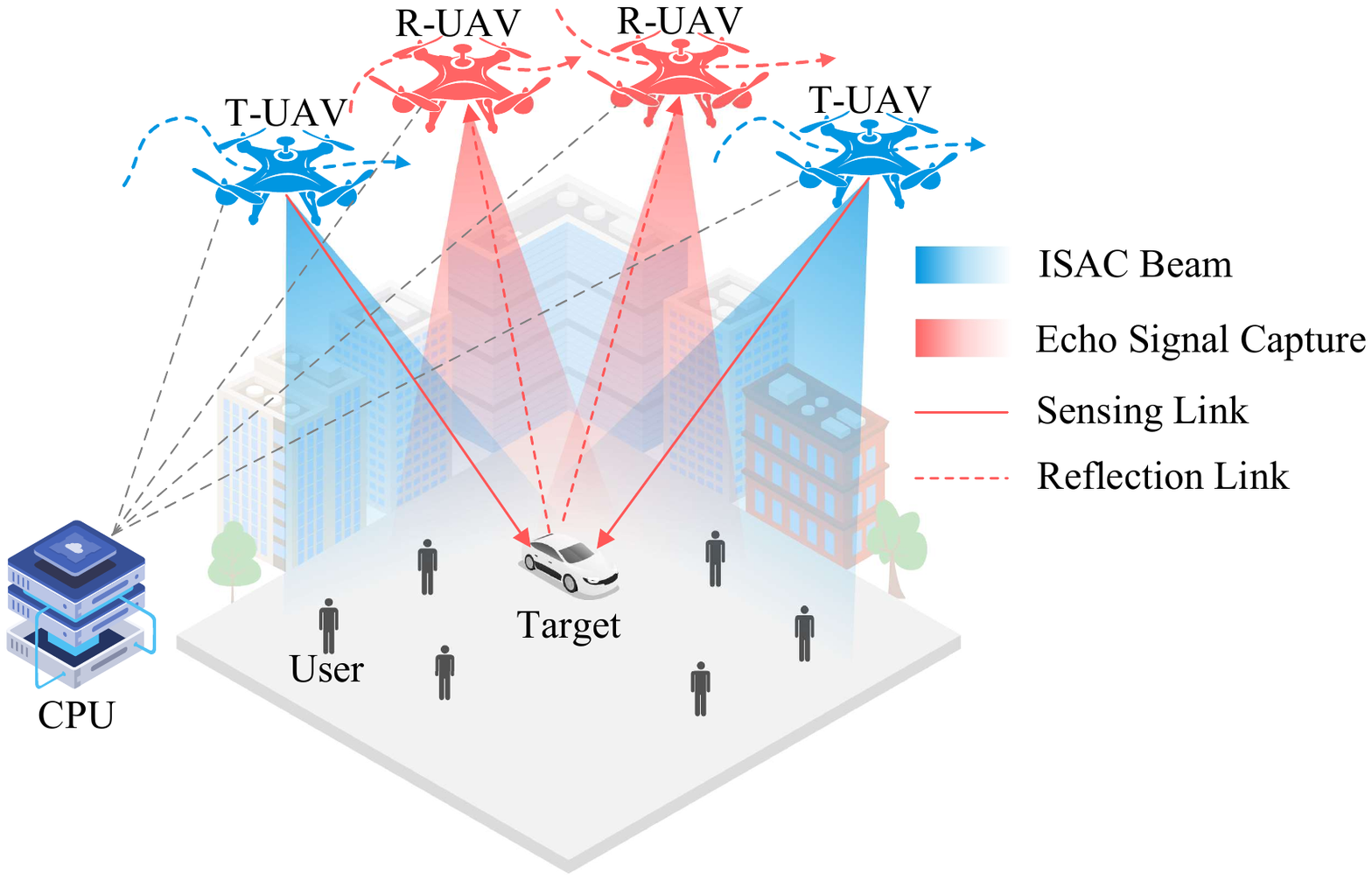}
    \caption{Considered low-altitude cell-free UAV-ISAC network.}
    \label{fig_1}
\vspace{-0.24cm}
\end{figure}

Fig.~\ref{fig_1} depicts the considered low-altitude cell-free multi-static UAV-ISAC network. The UAVs are divided into a transmitting group $\mathcal{M}_t$ and a receiving group $\mathcal{M}_r$, with $M_t=|\mathcal{M}_t|$ and $M_r=|\mathcal{M}_r|$. All UAV indices are collected in $\mathcal{M}=\mathcal{M}_t\cup\mathcal{M}_r$, so that $M=|\mathcal{M}|=M_t+M_r$. %
The global UAV indices are $\mathcal M_t=\{1,\ldots,M_t\}$ and $\mathcal M_r=\{M_t+1,\ldots,M\}$.
A \bodytextformat{central processing unit (CPU)} coordinates data sharing, timing synchronization, beamformer control, and trajectory planning.
The Tx UAVs jointly provide downlink transmission to the user set $\mathcal{K}$, where $K=|\mathcal{K}|$, and also sense one point target.
Each Tx UAV is equipped with an $N_t$-element \bodytextformat{uniform linear array (ULA)} connected to a fully connected hybrid beamformer with $N_{\mathrm{RF}}<N_t$ RF chains.
The Rx UAVs carry $N_r$-element ULAs and forward the received target echoes to the CPU for cooperative multi-static processing.
\begin{bodytextblock}
Both the Tx and Rx UAVs use vertical ULAs, as in~\cite{TVTrevLyu2023,TVTrevLi2024}.
Their axes are assumed to remain aligned with the global vertical direction during flight.
\end{bodytextblock}
The transmitted stream index set is $\mathcal{I}=\mathcal{K}\cup\mathcal{J}$, where $\mathcal{J}$ contains $J=|\mathcal{J}|$ dedicated sensing streams.

The mission horizon is divided into $T$ slots of equal length $\delta_t$, with the slot indexed by $\mathcal{T}=\{1,\ldots,T\}$.
All UAVs fly at altitude $H$ inside an $L_x\times L_y$ horizontal service area.
For UAV $m\in\mathcal{M}$, its horizontal location in slot $t$ is written as $\mathbf{q}_m[t]=[q_m^x[t],q_m^y[t]]^T\in\mathbb{R}^2$.
In slot $t$, user $k$ is located at $\mathbf{g}_k[t]=[g_k^x[t],g_k^y[t]]^T$. 
\begin{bodytextblock}
The horizontal sensing location in slot $t$ is denoted by $\mathbf t_s[t]=[t_s^x[t],t_s^y[t]]^T$.\footnote{\color{black}The sensing location can be selected from an area of interest or specified using prior information~\cite{TVTrevLyu2023,TVTrevMeng2023}.}
\end{bodytextblock}

\subsection{Signal Model}
\vspace{-0.08cm}

For Tx UAV $m_t$ and slot $t$, let $\mathbf{F}_{m_t}[t]\in\mathbb{C}^{N_t\times N_{\mathrm{RF}}}$ be the analog beamforming matrix. The digital beamformers assigned to communication stream $k$ and sensing stream $j$ are $\mathbf{w}_{m_t,k}[t]\in\mathbb{C}^{N_{\mathrm{RF}}\times 1}$ and $\mathbf{w}_{m_t,j}[t]\in\mathbb{C}^{N_{\mathrm{RF}}\times 1}$, respectively. The transmitted signal at Tx UAV $m_t$ is
\begin{align}
\mathbf{x}_{m_t}[t]
&\!\!=\!\!\sum_{k\in\mathcal{K}}\mathbf{F}_{m_t}[t]\mathbf{w}_{m_t,k}[t]x_k[t]
\!\!+\!\!\sum_{j\in\mathcal{J}}\mathbf{F}_{m_t}[t]\mathbf{w}_{m_t,j}[t]x_{j}[t] \nonumber\\
&\!\!=\!\!\sum_{i\in\mathcal{I}}\mathbf{F}_{m_t}[t]\mathbf{w}_{m_t,i}[t]x_i[t],
\label{eq:composite_signal}
\end{align}
where $x_k[t]\sim\mathcal{CN}(0,1)$ denotes the data symbol for user $k$, and $x_{j}[t]$ denotes a unit-power sensing waveform.
The streams are independent and satisfy $\mathbb{E}[x_i[t]x_{i'}^*[t]]=0$ for any $i\neq i'$.

The analog beamformer is realized by phase shifters.
Every nonzero entry of $\mathbf F_{m_t}[t]$ satisfies $[\mathbf F_{m_t}[t]]_{r,c}\in\mathcal A$, where
$\mathcal{A}=\mathcal{A}_C\triangleq\{e^{\jmath\theta}\mid \theta\in[0,2\pi]\}$ for continuous phase shifters and
$\mathcal{A}=\mathcal{A}_D\triangleq\{e^{\jmath 2\pi m/2^\kappa}\mid m=0,\ldots,2^\kappa-1\}$ for $\kappa$-bit phase shifters.
The RF-chain number and phase shifter resolution are used to model the main hardware constraints of SWaP-limited UAV transmitters.

\subsection{Cooperative Communication Model}\label{sec:communication}
\vspace{-0.08cm}

Low-altitude UAV deployment is assumed to yield LoS-dominated air-to-ground propagation.
Thus, the channel between Tx UAV $m_t$ and user $k$ in slot $t$ is written as
\begin{equation}
\label{eq:comm_channel}\mathbf{h}_{m_t,k}[t]=\frac{\sqrt{\beta_0}}{d_{m_t,k}[t]}\mathbf{a}_{m_t,k}[t].
\end{equation}
\begin{bodytextblock}
Here, $d_{m_t,k}[t]=\sqrt{\|\mathbf q_{m_t}[t]-\mathbf g_k[t]\|_2^2+H^2}$ is the link distance in meters, and $\beta_0$ is the reference channel power gain in linear scale.
\end{bodytextblock}
The corresponding ULA response is
$\mathbf{a}_{m_t,k}[t]
=[1,\ldots,e^{\jmath\frac{2\pi d}{\lambda}
(N_t-1)\cos\theta_{m_t,k}[t]}]^T$,
\begin{bodytextblock}
where $d$ is the antenna spacing,
$\lambda=c/f_c$ is the carrier wavelength, and
$\theta_{m_t,k}[t]=\arccos(H/d_{m_t,k}[t])$
denotes the angle of departure (AoD) relative to the
vertical array axis.
\end{bodytextblock}

Let
$\bar{\mathbf{q}}[t]=[\mathbf{q}_1^T[t],\ldots,\mathbf{q}_{M}^T[t]]^T$,
$\bar{\mathbf{h}}_k(\bar{\mathbf{q}}[t])=[\mathbf{h}_{1,k}^T[t],\ldots,\mathbf{h}_{M_t,k}^T[t]]^T\in\mathbb{C}^{M_tN_t\times 1}$,
$\bar{\mathbf{F}}[t]=\mathrm{blkdiag}(\mathbf{F}_1[t],\ldots,\mathbf{F}_{M_t}[t])\in\mathbb{C}^{M_tN_t\times M_tN_{\mathrm{RF}}}$, and
$\bar{\mathbf{w}}_i[t]=[\mathbf{w}_{1,i}^T[t],\ldots,\mathbf{w}_{M_t,i}^T[t]]^T\in\mathbb{C}^{M_tN_{\mathrm{RF}}\times 1}$.
With these stacked variables, the received signal of user $k$ is
\begin{align}
 y_k^{(c)}[t]
&=\sum_{m_t\in\mathcal{M}_t}\mathbf{h}_{m_t,k}^H[t]\mathbf{x}_{m_t}[t]+n_k[t] \nonumber\\
&=\bar{\mathbf{h}}_k^H[t]\bar{\mathbf{F}}[t]\bar{\mathbf{w}}_k[t]x_k[t]
+\!\!\!\!\!\!\!\sum_{k'\in\mathcal{K}\setminus\{k\}} \!\!\!\! \!\!\bar{\mathbf{h}}_k^H[t]\bar{\mathbf{F}}[t]\bar{\mathbf{w}}_{k'}[t]x_{k'}[t] \nonumber\\
&\quad +\sum_{j\in\mathcal{J}}\bar{\mathbf{h}}_k^H[t]\bar{\mathbf{F}}[t]\bar{\mathbf{w}}_{j}[t]x_{j}[t]+n_k[t],
\label{eq:rx_signal}
\end{align}
where $n_k[t]\sim\mathcal{CN}(0,\sigma_k^2)$.
For brevity, the dependence of $\bar{\mathbf{h}}_k[t]$ on $\bar{\mathbf{q}}[t]$ is omitted when no ambiguity arises.
The corresponding SINR is
\begin{align}
\!\!\!\!\gamma^{(c)}_k [t] =\! \frac{|\bar{\mathbf{h}}_k^H[t] \bar{\mathbf{F}}[t] \bar{\mathbf{w}}_k[t]|^2}
{\sum\limits_{k' \neq k} \!\!\! |\bar{\mathbf{h}}_k^H[t] \bar{\mathbf{F}}[t] \bar{\mathbf{w}}_{k'}[t]|^2
\!\!+\!\!\! \sum\limits_{j \in \mathcal{J}}\!\! |\bar{\mathbf{h}}_k^H[t] \bar{\mathbf{F}}[t] \bar{\mathbf{w}}_{j}[t]|^2\!\! + \! \sigma_k^2}.
\label{eq:comm_sinr}
\end{align}
The achievable rate of user $k$ is $R_k^{(c)}[t]=\log_2(1+\gamma_k^{(c)}[t])$.

\subsection{Sensing Model}
\label{sec:sensing}
\vspace{-0.08cm}

For target echo propagation, the bistatic channel associated with
Tx UAV $m_t$ and Rx UAV $m_r$ in slot $t$ is defined as
\begin{equation}
\label{eq:G_mtmr_q}
\mathbf{G}_{m_r,m_t}(\bar{\mathbf{q}}[t])
=\alpha_s\sqrt{\beta_{m_r,m_t}[t]}
\mathbf{a}_{m_r,s}[t]\mathbf{a}_{m_t,s}^H[t].
\end{equation}
The vectors $\mathbf{a}_{m_t,s}[t]\in\mathbb{C}^{N_t\times1}$
and $\mathbf{a}_{m_r,s}[t]\in\mathbb{C}^{N_r\times1}$ are the
transmit and receive steering vectors toward the sensing location
$\mathbf{t}_s[t]$, respectively.
The scalar $\alpha_s\sim\mathcal{CN}(0,1)$ models the normalized
target scattering coefficient and is independent of the transmitted
symbols and receiver noise.
Following the radar range equation~\cite{10494224},
$\beta_{m_r,m_t}[t]
=\frac{\lambda^2\sigma_{\mathrm{RCS}}^2}{(4\pi)^3}
d_{m_t,s}^{-2}[t]d_{m_r,s}^{-2}[t]$,
where $d_{m,s}[t]
=\sqrt{\|\mathbf{q}_m[t]-\mathbf{t}_s[t]\|_2^2+H^2}$
is the distance between UAV and sensing location,
$\sigma_{\mathrm{RCS}}^2$ is the average bistatic radar
cross-section (RCS).

We adopt the Swerling-I model~\cite{10742291}, under which the
target scattering coefficient remains constant within one coherent
processing interval and changes independently across intervals.
Coherent joint processing among the distributed UAVs is assumed
through CPU-coordinated synchronization.

\bodytextformat{
Let $\mathcal{H}_0$ and $\mathcal{H}_1$ denote target absence and
presence at $\mathbf{t}_s[t]$, respectively.
Accordingly, the signal received at Rx UAV $m_r$ is
\begin{equation}
\label{eq:yr_mt}
\mathbf{y}_{m_r}^{(s)}[t]
=
\begin{cases}
\mathbf{n}_{m_r}[t],
& \mathcal{H}_0,\\
\displaystyle
\sum_{m_t\in\mathcal{M}_t}
\mathbf{G}_{m_r,m_t}(\bar{\mathbf{q}}[t])
\mathbf{x}_{m_t}[t]
+
\mathbf{n}_{m_r}[t],
& \mathcal{H}_1,
\end{cases}
\end{equation}
}where
$\mathbf{n}_{m_r}[t]\sim
\mathcal{CN}(\mathbf{0},\sigma_n^2\mathbf{I}_{N_r})$.
Under $\mathcal{H}_1$, stacking the received echoes from all Rx UAVs gives
\begin{equation}
\label{eq:compact_model}
\bar{\mathbf{y}}^{(s)}[t]
=
\alpha_s
\bar{\mathbf{A}}(\bar{\mathbf{q}}[t])
\bar{\mathbf{x}}[t]
+
\bar{\mathbf{n}}[t],
\end{equation}
where
$\bar{\mathbf{x}}[t]
=
[\mathbf{x}_1^T[t],\ldots,\mathbf{x}_{M_t}^T[t]]^T$,
$\bar{\mathbf{n}}[t]
=
[\mathbf{n}_{m}^T[t]]_{m\in\mathcal{M}_r}^T
\sim
\mathcal{CN}(\mathbf{0},
\sigma_n^2\mathbf{I}_{M_rN_r})$, and
\begin{equation}
\label{eq:A_rankone}
\bar{\mathbf{A}}(\bar{\mathbf{q}}[t])
=
\sqrt{
\frac{\lambda^2\sigma_{\mathrm{RCS}}^2}{(4\pi)^3}
}
\bar{\mathbf{a}}_r[t]
\bar{\mathbf{a}}_t^H[t].
\end{equation}
The stacked steering vectors are
$\bar{\mathbf{a}}_r[t]
=
[\tilde{\mathbf{a}}_{m,s}^T[t]]_{m\in\mathcal{M}_r}^T$
and
$\bar{\mathbf{a}}_t[t]
=
[\tilde{\mathbf{a}}_{m,s}^T[t]]_{m\in\mathcal{M}_t}^T$,
where
$\tilde{\mathbf{a}}_{m,s}[t]
=
\mathbf{a}_{m,s}[t]/d_{m,s}[t]$.

\begin{bodytextblock}
Let $\mathbf{u}[t]\in\mathbb{C}^{M_rN_r\times1}$ denote the
receive beamformer. Using $\mathbb{E}[|\alpha_s|^2]=1$, the average sensing SNR after spatial combining is
\begin{align}
\label{eq:sensing_snr_u}
&\gamma^{(s)}
\big(
\bar{\mathbf{q}}[t],
\bar{\mathbf{F}}[t],
\bar{\mathbf{W}}[t],
\mathbf{u}[t]
\big)
\nonumber\\
&=
\frac{
\left\|
\mathbf{u}^H[t]
\bar{\mathbf{A}}(\bar{\mathbf{q}}[t])
\bar{\mathbf{F}}[t]
\bar{\mathbf{W}}[t]
\right\|_2^2
}{
\sigma_n^2
\left\|
\mathbf{u}[t]
\right\|_2^2
},
\end{align}
where
$\bar{\mathbf{W}}[t]
=
[\bar{\mathbf{w}}_1[t],\ldots,
\bar{\mathbf{w}}_{|\mathcal{I}|}[t]]$.

Since $\bar{\mathbf A}[t]$ is rank one,
the receive beamformer is determined by maximizing
\eqref{eq:sensing_snr_u} over $\mathbf{u}[t]$. The optimal
solution is given by
\begin{equation}
\label{eq:optimal_receive_beamformer}
\mathbf{u}^{\star}[t]
\propto
\bar{\mathbf{a}}_r[t].
\end{equation}
Setting
$\mathbf{u}^{\star}[t]=\bar{\mathbf{a}}_r[t]/\sigma_n^2$
and substituting it into \eqref{eq:sensing_snr_u} yields
\begin{align}
\label{eq:Rayleigh}
&\gamma^{(s)}
\big(
\bar{\mathbf{q}}[t],
\bar{\mathbf{F}}[t],
\bar{\mathbf{W}}[t]
\big)
=
\frac{
\left\|
\bar{\mathbf{A}}(\bar{\mathbf{q}}[t])
\bar{\mathbf{F}}[t]
\bar{\mathbf{W}}[t]
\right\|_F^2
}{
\sigma_n^2
}.
\end{align}
Hence, the optimal receive beamformer is available in closed form
and does not need to be included as an additional optimization
variable.

\noindent\textit{Remark 1 (Sensing metric):}
With $\bar{\mathbf x}[t]$ known at the CPU, the
Neyman--Pearson detector for (7) gives
\begin{equation*}
P_{\mathrm D}[t\mid\bar{\mathbf x}[t];\mathbf u[t]]
=
P_{\mathrm{FA}}^{\displaystyle\left(
1+
\frac{
|\mathbf u^H[t]\bar{\mathbf A}(\bar{\mathbf q}[t])
\bar{\mathbf x}[t]|^2
}{
\sigma_n^2\|\mathbf u[t]\|_2^2
}
\right)^{-1}},
\end{equation*}
where $P_{\mathrm{FA}}\in(0,1)$ is the prescribed
false-alarm probability. For fixed $P_{\mathrm{FA}}$,
the detection probability increases with the SNR
in this expression. Averaging this SNR over the
transmitted symbols yields the sensing metric in~(9).
\end{bodytextblock}

\vspace{-0.08cm}
\subsection{Problem Formulation}\label{sec:problem}
\vspace{-0.08cm}

The UAV trajectories, analog beamformers, and digital beamformers are jointly optimized under two criteria.
For compact notation, collect the trajectory and beamforming variables as
$\mathcal{Q}=\{\bar{\mathbf{q}}[t]\}_{t=1}^{T}$,
$\mathcal{F}=\{\bar{\mathbf{F}}[t]\}_{t=1}^{T}$, and
$\mathcal{W}=\{\bar{\mathbf{W}}[t]\}_{t=1}^{T}$. The WSR-oriented design is written as
\begin{subequations}\label{P1}
\begin{align}
\mathbb{P}_1\quad &\max_{\mathcal{Q},\mathcal{F},\mathcal{W}} \quad \frac{1}{T}\sum_{t=1}^{T}\sum_{k=1}^{K}\omega_k R_k^{(c)}(\bar{\mathbf{q}}[t],\bar{\mathbf{F}}[t],\bar{\mathbf{W}}[t]) \label{P1_obj}\\
\text{s.t.}\quad
&\sum_{i\in\mathcal{I}}\|\mathbf{F}_{m_t}[t]\mathbf{w}_{m_t,i}[t]\|_2^2\leq P_{m_t},\quad \forall m_t,t, \label{P1_power}\\
&\gamma^{(s)}(\bar{\mathbf{q}}[t],\bar{\mathbf{F}}[t],\bar{\mathbf{W}}[t])\geq \gamma_{\mathrm{sen}},\quad \forall t, \label{P1_SNRs}\\
&[\mathbf{F}_{m_t}[t]]_{r,c}\in\mathcal{A},\quad \forall m_t,r,c, \label{P1_F}\\
&\mathbf{q}_m[1]=\mathbf{q}_m^I,\quad \forall m, \label{P1_Position1}\\
&\mathbf{q}_m[T]=\mathbf{q}_m^F,\quad \forall m, \label{P1_PositionT}\\
&\|\mathbf{q}_m[t]-\mathbf{q}_{m'}[t]\|_2^2\geq d_{\min}^2,\quad \forall m \neq m',t, \label{P1_dist}\\
&\|\mathbf{q}_m[t+1]-\mathbf{q}_m[t]\|_2^2\leq (v_{\max}\delta_t)^2,\quad \forall m,t, \label{P1_velocity}\\
&0\leq q_m^x[t]\leq L_x,\quad 0\leq q_m^y[t]\leq L_y,\quad \forall m,t. \label{P1_area}
\end{align}
\end{subequations}
The MMF maximization problem is formulated as
\begin{subequations}\label{P2}
\begin{align}
\mathbb{P}_2\quad &\max_{\mathcal{Q},\mathcal{F},\mathcal{W}} \min_{k\in\mathcal{K}} \quad \frac{1}{T}\sum_{t=1}^{T}R_k^{(c)}(\bar{\mathbf{q}}[t],\bar{\mathbf{F}}[t],\bar{\mathbf{W}}[t])\\
\text{s.t.}\quad &\eqref{P1_power},\ \eqref{P1_SNRs},\ \eqref{P1_F},\ \eqref{P1_Position1},\ \eqref{P1_PositionT},\ \eqref{P1_dist},\ \eqref{P1_velocity},\ \eqref{P1_area}.\nonumber
\end{align}
\end{subequations}
Here, $\omega_k>0$ is the WSR weight of user $k$.
Constraint \eqref{P1_power} enforces the per-UAV transmit power budget, while \eqref{P1_SNRs} guarantees the required sensing SNR.
Constraint \eqref{P1_F} specifies the feasible phase shifter set, while \eqref{P1_Position1}-\eqref{P1_area} impose the initial/final locations, collision avoidance, maximum velocity, and horizontal flight-region limits.

\section{Joint WSR Hybrid Beamforming and Trajectory Design}
\vspace{-0.1cm}

Directly solving P1 is challenging because of the coupled non-convex terms.
Therefore, the penalty dual decomposition (PDD) framework~\cite{9120361} is used, which handles such couplings by moving them into equality constraints.

\subsection[Transformation of Problem P1]{Transformation of Problem $\mathbb{P}_1$}
\vspace{-0.1cm}

Directly applying block coordinate descent (BCD) to $\mathbb{P}_1$ remains intractable, since the analog beamformer, digital beamformer, and UAV trajectories are tightly coupled in both the objective function and the constraints.
Hence, we introduce $\mathcal{P}=\{\mathbf{P}[t]\}_{t=1}^{T}$, $\mathcal{V}=\{\mathbf{V}[t]\}_{t=1}^{T}$, and $\mathcal{Z}=\{\mathbf{Z}[t]\}_{t=1}^{T}$.
At each slot $t$, define $\mathbf{P}[t]\in\mathbb{C}^{K\times |\mathcal{I}|}$, $\mathbf{V}[t]\in\mathbb{C}^{M_tN_t\times |\mathcal{I}|}$, and $\mathbf{Z}[t]\in\mathbb{C}^{M_rN_r\times |\mathcal{I}|}$ as
\begin{align}
\mathbf{P}[t] &= \bar{\mathbf{H}}^H(\bar{\mathbf{q}}[t])\bar{\mathbf{F}}[t]\bar{\mathbf{W}}[t], \label{aux:P}\\
\mathbf{V}[t] &= \bar{\mathbf{F}}[t]\bar{\mathbf{W}}[t], \label{aux:V}\\
\mathbf{Z}[t] &= \bar{\mathbf{A}}(\bar{\mathbf{q}}[t])\bar{\mathbf{F}}[t]\bar{\mathbf{W}}[t], \label{aux:Z}
\end{align}
where $\bar{\mathbf{H}}(\bar{\mathbf{q}}[t]) = [\bar{\mathbf{h}}_1[t], \ldots, \bar{\mathbf{h}}_K[t]]$.
Let $\mathbf p_k[t]=[p_{k,1}[t],\ldots,p_{k,|\mathcal I|}[t]]^T$ denote the transpose of the $k$-th row of $\mathbf P[t]$, i.e., $p_{k,i}[t]=[\mathbf P[t]]_{k,i}$. Then $R_k^{(c)}(\mathbf p_k[t])$ is obtained from \eqref{eq:comm_sinr} by replacing $\bar{\mathbf h}_k^H[t]\bar{\mathbf F}[t]\bar{\mathbf w}_i[t]$ with $p_{k,i}[t]$.
For notational brevity, denote $\bar{\mathbf{H}}(\bar{\mathbf{q}}[t])$ and $\bar{\mathbf{A}}(\bar{\mathbf{q}}[t])$ as $\bar{\mathbf{H}}[t]$ and $\bar{\mathbf{A}}[t]$ when the trajectory is fixed.

Under the equality constraints \eqref{aux:P}-\eqref{aux:Z}, the power and sensing SNR constraints can be equivalently written as
\begin{align}
&\sum_{i \in \mathcal{I}} \|\mathbf{v}_{m_t,i}[t]\|_2^2 \le P_{m_t}, \quad \forall m_t , t, \label{cons:power_V}\\
& \frac{\big\| \mathbf{Z}[t] \big\|_F^2}{\sigma_{n}^2} \ge \gamma_{\mathrm{sen}} \quad \forall t. \label{cons:snr_Z}
\end{align}
where $\mathbf{v}_{m_t,i}[t]$ denotes the subvector of $\mathbf{V}[t]$ corresponding to Tx UAV $m_t$ and stream $i$, i.e., $\mathbf{v}_{m_t,i}[t]=\mathbf{F}_{m_t}[t]\mathbf{w}_{m_t,i}[t]$ under \eqref{aux:V}.
The WSR problem is then equivalently written as
\begin{align}
\mathbb{P}_3\quad &\max_{\mathcal{Q},\mathcal{F},\mathcal{W},\mathcal{P},\mathcal{V},\mathcal{Z}} \quad  \frac{1}{T}\sum_{t=1}^{T} \sum_{k=1}^K \omega_k
R_k^{(c)}(\mathbf{p}_k[t]) \label{P3_obj}  \\
\text{s.t.} & \quad  \eqref{P1_F},\  \eqref{P1_Position1} ,\eqref{P1_PositionT} ,\ \eqref{P1_dist},\ \eqref{P1_velocity},\ \eqref{P1_area} \nonumber \\
& \quad \eqref{aux:P},\ \eqref{aux:V},\  \eqref{aux:Z} ,\ \eqref{cons:power_V},\ \eqref{cons:snr_Z}.\nonumber
\end{align}
In $\mathbb{P}_3$, the main couplings among the trajectory-dependent channels, analog beamformers, and digital beamformers are collected in the equality constraints \eqref{aux:P}-\eqref{aux:Z}.

Introduce dual variables $\{\mathbf{U}[t]\}_{t=1}^{T}$, $\{\mathbf{Y}[t]\}_{t=1}^{T}$, and $\{\mathbf{T}[t]\}_{t=1}^{T}$ associated with \eqref{aux:P}, \eqref{aux:V}, and \eqref{aux:Z}, respectively.
After adding quadratic penalties to the equality residuals, the augmented Lagrangian (AL) subproblem with penalty parameters $\{\rho[t]\}_{t=1}^{T}>0$ becomes
\begin{align}
&\mathbb{P}_4  \quad  \max_{\Omega} \quad
\mathcal{L}_A(\Omega)=\frac{1}{T}\sum_{t=1}^{T}\sum_{k=1}^K \omega_k  R_k^{(c)}\big(\mathbf p_k[t]\big) \nonumber\\
&-\sum_{t=1}^{T}\frac{1}{2\rho[t]}\big\|\mathbf{P}[t] \!- \!\bar{\mathbf{H}}^H\big(\bar{\mathbf{q}}[t]\big)\bar{\mathbf{F}}[t]\bar{\mathbf{W}}[t]  + \rho[t]\mathbf{U}[t]\big\|_F^2 \nonumber\\
&-\sum_{t=1}^{T}\frac{1}{2\rho[t]}\big\|\mathbf{V}[t]\! -\! \bar{\mathbf{F}}[t]\bar{\mathbf{W}}[t] + \rho[t]\mathbf{Y}[t]\big\|_F^2 \nonumber\\
&-\sum_{t=1}^{T}\frac{1}{2\rho[t]}\big\|\mathbf{Z}[t]\! -\! \bar{\mathbf{A}}\big(\bar{\mathbf{q}}[t]\big)\bar{\mathbf{F}}[t]\bar{\mathbf{W}}[t] + \rho[t]\mathbf{T}[t]\big\|_F^2 \label{P4_obj} \\
&\text{s.t.}\quad  \eqref{P1_F} ,\ \eqref{P1_Position1} ,\ \eqref{P1_PositionT} ,\ \eqref{P1_dist} ,\ \eqref{P1_velocity},\ \eqref{P1_area} ,\  \eqref{cons:power_V} ,\ \eqref{cons:snr_Z}. \nonumber
\end{align}
Here, $\Omega = \{ \bar{\mathbf{q}}[t], \bar{\mathbf{F}}[t], \bar{\mathbf{W}}[t], \mathbf{P}[t], \mathbf{V}[t], \mathbf{Z}[t]\}_{\forall t}$ collects the primal variables.
The resulting PDD procedure uses two loops: the inner loop updates the primal blocks by maximizing the AL function, and the outer loop adjusts the dual variables and $\{\rho[t]\}_{t=1}^{T}$ to reduce constraint violations.

\subsection[Solving the AL Problem P4]{Solving the AL Problem $\mathbb{P}_4$}\label{sec:wsr_block_updates}\label{SolveP4}

At inner step $n$ of outer PDD iteration $\nu$, the AL problem $\mathbb{P}_4$ is handled by the block successive upper-bound minimization (BSUM) method~\cite{120891009}, which updates the decomposed variable blocks iteratively.

\subsubsection{Optimization of $\mathcal{W}$}

Fixing $\mathcal{Q}^{(\nu,n)}$, $\mathcal{P}^{(\nu,n)}$, $\mathcal{F}^{(\nu,n)}$, $\mathcal{V}^{(\nu,n)}$, and $\mathcal{Z}^{(\nu,n)}$, the terms involving $\mathcal{W}$ decouple over the time slots. Thus, $\mathcal{W}$ can be updated separately for each $t\in\mathcal{T}$, leading to the following unconstrained least-squares problem:
\begin{align}\label{P_W}
\min_{\bar{\mathbf{W}}[t]} \quad
&\left\| \big(\bar{\mathbf{H}}^{(\nu,n)}[t]\big)^H \bar{\mathbf{F}}^{(\nu,n)}[t] \bar{\mathbf{W}}[t]- \mathbf{\Gamma}^{(\nu,n)}[t]   \right\|_F^2 \nonumber \\
+ &\left\| \bar{\mathbf{F}}^{(\nu,n)}[t] \bar{\mathbf{W}}[t] - \mathbf{\Upsilon}^{(\nu,n)}[t]  \right\|_F^2 \nonumber \\
+  &\left\| \bar{\mathbf{A}}^{(\nu,n)}[t] \bar{\mathbf{F}}^{(\nu,n)}[t] \bar{\mathbf{W}}[t] - \mathbf{\Lambda}^{(\nu,n)}[t]   \right\|_F^2.
\end{align}
Here, the three reference matrices are defined as
$\mathbf{\Gamma}^{(\nu,n)}[t] = \mathbf{P}^{(\nu,n)}\![t] + \rho^{(\nu)}\![t] \mathbf{U}^{(\nu)}\![t]$,
$\mathbf{\Upsilon}^{(\nu,n)}[t]= \mathbf{V}^{(\nu,n)}\![t] + \rho^{(\nu)}\![t] \mathbf{Y}^{(\nu)}\![t]$, and
$\mathbf{\Lambda}^{(\nu,n)}[t] = \mathbf{Z}^{(\nu,n)}\![t] + \rho^{(\nu)}\![t] \mathbf{T}^{(\nu)}\![t]$.

Since \eqref{P_W} is an unconstrained convex quadratic problem with respect to $\bar{\mathbf{W}}[t]$, the first-order optimality condition is sufficient for global optimality. Accordingly, the update of $\bar{\mathbf{W}}[t]$ is given in \eqref{eq:W_update} at the top of the next page.

\begin{figure*}[!t]
\normalsize
\begin{align}
\bar{\mathbf{W}}^\star\![t]
=&
\Big[
\big(\bar{\mathbf{F}}^{(\nu,n)}\![t]\big)^H
\Big(
\mathbf{I}_{M_t N_t}
+
\big(\bar{\mathbf{A}}^{(\nu,n)}\![t]\big)^H
\bar{\mathbf{A}}^{(\nu,n)}\![t]
+
\bar{\mathbf{H}}^{(\nu,n)}\![t]
\big(\bar{\mathbf{H}}^{(\nu,n)}\![t]\big)^H
\Big)
\bar{\mathbf{F}}^{(\nu,n)}\![t]
\Big]^\dagger \nonumber
\\
&\cdot
\big(\bar{\mathbf{F}}^{(\nu,n)}\![t]\big)^H
\Big[
\bar{\mathbf{H}}^{(\nu,n)}\![t]
\mathbf{\Gamma}^{(\nu,n)}[t]
+
\mathbf{\Upsilon}^{(\nu,n)}[t]
+
\big(\bar{\mathbf{A}}^{(\nu,n)}\![t]\big)^H
\mathbf{\Lambda}^{(\nu,n)}[t]
\Big].\label{eq:W_update}
\end{align}
\vspace{-0.8cm}
\end{figure*}

\subsubsection{Optimization of $\mathcal{F}$}

Given $\mathcal{Q}^{(\nu,n)}$, $\mathcal{P}^{(\nu,n)}$, $\mathcal{W}^{(\nu,n+1)}$, $\mathcal{V}^{(\nu,n)}$ and $\mathcal{Z}^{(\nu,n)}$, the subproblem for optimizing the analog beamformer $\bar{\mathbf{F}}[t]$ is given by:
\begin{subequations}\label{P_F}
\begin{align}
\min_{\bar{\mathbf{F}}[t]} \quad & \left\| \bar{\mathbf{F}}[t] \bar{\mathbf{W}}^{(\nu,n+1)}[t] - \mathbf{\Upsilon}^{(\nu,n)}[t]  \right\|_F^2   \nonumber \\
+& \left\| (\bar{\mathbf{H}}^{(\nu,n)}[t])^H \bar{\mathbf{F}}[t] \bar{\mathbf{W}}^{(\nu,n+1)}[t]- \mathbf{\Gamma}^{(\nu,n)}[t]   \right\|_F^2 \nonumber \\
+& \left\| \bar{\mathbf{A}}^{(\nu,n)}[t] \bar{\mathbf{F}}[t] \bar{\mathbf{W}}^{(\nu,n+1)}[t] - \mathbf{\Lambda}^{(\nu,n)}[t]   \right\|_F^2  \\
\text{s.t.} \quad & \eqref{P1_F}.
\end{align}
\end{subequations}
After discarding constants independent of $\bar{\mathbf{F}}[t]$, \eqref{P_F} can be written as
\begin{subequations}\label{P_F_Trace}
\begin{align}
\min_{\bar{\mathbf{F}}[t]} \quad & \operatorname{Tr}\big( \bar{\mathbf{F}}^H[t] \mathbf{B}^{(\nu,n)}[t] \bar{\mathbf{F}}[t] \mathbf{D}^{(\nu,n)}[t] \big) \nonumber \\ 
&- 2 \Re \big\{ \operatorname{Tr}\big(\bar{\mathbf{F}}^H[t] \mathbf{C}^{(\nu,n)}[t]\big) \big\}\\
\text{s.t.} \quad & [\bar{\mathbf{F}}[t]]_{r,c} \in \mathcal{A}, \quad \forall (r,c) \in \Theta, \label{P1_F_modulus} \\
& [\bar{\mathbf{F}}[t]]_{r,c} = 0, \quad \forall (r,c) \notin \Theta, \label{P1_F_sparsity}
\end{align}
\end{subequations}
where $\Theta$ denotes the set of indices corresponding to the block-diagonal entries of $\bar{\mathbf{F}}[t]$, and $\mathbf{B}^{(\nu,n)}[t]$, $\mathbf{C}^{(\nu,n)}[t]$, $\mathbf{D}^{(\nu,n)}[t]$ are defined in \eqref{eq:B_def}-\eqref{eq:D_def} at the top of next page.

\begin{figure*}[!t]
\normalsize
\begin{align}
\mathbf{B}^{(\nu,n)}[t]
&=
\mathbf{I}_{M_t N_t}
+
\big(\bar{\mathbf{A}}^{(\nu,n)}[t]\big)^H
\bar{\mathbf{A}}^{(\nu,n)}[t]
+
\bar{\mathbf{H}}^{(\nu,n)}[t]
\big(\bar{\mathbf{H}}^{(\nu,n)}[t]\big)^H,
\label{eq:B_def} \\
\mathbf{C}^{(\nu,n)}[t]
&=
\left[
\bar{\mathbf{H}}^{(\nu,n)}[t]
\mathbf{\Gamma}^{(\nu,n)}[t]
+
\big(\bar{\mathbf{A}}^{(\nu,n)}[t]\big)^H
\mathbf{\Lambda}^{(\nu,n)}[t]
+
\mathbf{\Upsilon}^{(\nu,n)}[t]
\right]
\big(\bar{\mathbf{W}}^{(\nu,n+1)}[t]\big)^H,
\label{eq:C_def} \\
\mathbf{D}^{(\nu,n)}[t]
&=
\bar{\mathbf{W}}^{(\nu,n+1)}[t]
\big(\bar{\mathbf{W}}^{(\nu,n+1)}[t]\big)^H.
\label{eq:D_def}
\end{align}
\hrulefill
\vspace{-0.15cm}
\end{figure*}

Given that $\mathbf{B}^{(\nu,n)}[t]$ and $\mathbf{D}^{(\nu,n)}[t]$ are positive semidefinite, problem \eqref{P_F_Trace} can be efficiently solved by updating the nonzero elements of $\bar{\mathbf{F}}[t]$ using the BCD method as in~\cite{8332507}.
Specifically, for a target element $[\bar{\mathbf{F}}[t]]_{r,c}$ with $(r,c)\in\Theta$, the optimization reduces to the following quadratic program:
\begin{align}
\min_{[\bar{\mathbf {F}}[t]]_{r,c}} \; &
a_{r,c}^{(\nu,n,\mu)} |[\bar{\mathbf{F}}[t]]_{r,c}|^2 - 2 \Re \{ (b_{r,c}^{(\nu,n,\mu)})^* [\bar{\mathbf{F}}[t]]_{r,c} \}, \label{P_F_BCD} \\
\text{s.t.} \; & [\bar{\mathbf{F}}[t]]_{r,c} \in \mathcal{A}.\nonumber
\end{align}
where the coefficients are
\begin{align}
&[a^{(\nu,n,\mu)}[t]]_{r,c} = [\mathbf B^{(\nu,n)}[t]]_{r,r} [\mathbf D^{(\nu,n)}[t]]_{c,c}, \label{eq:ab_elements_Fm} \\
&[b^{(\nu,n,\mu)}[t]]_{r,c} = [\mathbf B^{(\nu,n)}[t]]_{r,r} [\bar{\mathbf{F}}^{(\nu,n,\mu)}[t]]_{r,c} [\mathbf D^{(\nu,n)}[t]]_{c,c} \nonumber \\
& - [\mathbf B^{(\nu,n)}[t] \bar{\mathbf{F}}^{(\nu,n,\mu)}[t] \mathbf D^{(\nu,n)}[t]]_{r,c} + [\mathbf C^{(\nu,n)}[t]]_{r,c}.\label{eq:b_elements_Fm}
\end{align}
In \eqref{P_F_BCD}, the quadratic term $a_{r,c}^{(\nu,n,\mu)} |[\bar{\mathbf{F}}[t]]_{r,c}|^2$ in the objective function can be ignored without loss of optimality.
This is because $a_{r,c}^{(\nu,n,\mu)}$ is constant during the inner iteration, and $|[\bar{\mathbf{F}}[t]]_{r,c}|^2=1$ for both continuous and discrete phase shifters.
Consequently, for continuous phase shifters, minimizing \eqref{P_F_BCD} is equivalent to maximizing the real part of the linear term, yielding:
\begin{equation} \label{eq:CPS_sol}
[\bar{\mathbf{F}}^{(\mu+1)}[t]]_{r,c} = \exp\big(\jmath \angle [b^{(\nu,n,\mu)}[t]]_{r,c}\big).
\end{equation}
For the discrete-phase case, the feasible value is selected from the finite phase alphabet $\mathcal{A}_D$ i.e.,
\begin{equation} \label{eq:DPS_sol}
[\bar{\mathbf{F}}^{(\mu+1)}[t]]_{r,c} = \arg\max_{[\bar{\mathbf{F}}[t]]_{r,c} \in \mathcal{A}_D} \Re \big\{ [b^{(\nu,n,\mu)}[t]]_{r,c}^* [\bar{\mathbf{F}}[t]]_{r,c} \big\}.
\end{equation}
The entries with $(r,c)\notin\Theta$ are kept at zero to preserve the prescribed block-diagonal structure.
\textbf{Algorithm~\ref{alg:F_update}} is terminated once the relative variation of $\mathcal{L}_{\mathbf F}$ meets the tolerance $\epsilon_1$, or after $N_1^{\max}$ iterations.
The auxiliary matrix is $\mathbf{\Pi}^{(\mu)}[t]=\mathbf{B}^{(\nu,n)}[t]\bar{\mathbf F}^{(\mu)}[t]\mathbf{D}^{(\nu,n)}[t]$.

\begin{algorithm}[!t]
\footnotesize
\caption[Analog Beamformer Update]{Analog Beamformer Update for \eqref{P_F}}\label{alg:F_update}
\vspace{-0.1cm}
\begin{algorithmic}[1]
\STATE \textbf{Initialize}: $\mu = 0$, $\bar{\mathbf{F}}^{(0)}[t]=\bar{\mathbf{F}}^{(\nu,n)}[t]$, $\mathbf{\Pi}^{(0)}[t]=\mathbf{B}^{(\nu,n)}[t]\bar{\mathbf{F}}^{(0)}[t]\mathbf{D}^{(\nu,n)}[t]$, and $\{\epsilon_{1}, N_{1}^{\max}\}$.
\REPEAT
    \FOR{each $(r,c)\in\Theta$}
        \STATE Compute $\widetilde b_{r,c}= [\mathbf B^{(\nu,n)}[t]]_{r,r}[\bar{\mathbf F}^{(\mu)}[t]]_{r,c}[\mathbf D^{(\nu,n)}[t]]_{c,c}-[\mathbf{\Pi}^{(\mu)}[t]]_{r,c}+[\mathbf C^{(\nu,n)}[t]]_{r,c}$;
        \STATE Set $x=\exp(\jmath\angle\widetilde b_{r,c})$ for $\mathcal{A}=\mathcal{A}_C$, or $x=\arg\max_{a\in\mathcal{A}_D}\Re\{\widetilde b_{r,c}^{*}a\}$ for $\mathcal{A}=\mathcal{A}_D$;
        \STATE $\mathbf{\Pi}^{(\mu)}[t]\leftarrow \mathbf{\Pi}^{(\mu)}[t]+\big(x-[\bar{\mathbf F}^{(\mu)}[t]]_{r,c}\big)[\mathbf B^{(\nu,n)}[t]]_{:,r}[\mathbf D^{(\nu,n)}[t]]_{c,:}$;
        \STATE $[\bar{\mathbf F}^{(\mu)}[t]]_{r,c}\leftarrow x$;
    \ENDFOR
    \STATE Keep $[\bar{\mathbf F}^{(\mu)}[t]]_{r,c}=0$ for all $(r,c)\notin\Theta$, set $\bar{\mathbf F}^{(\mu+1)}[t]\leftarrow\bar{\mathbf F}^{(\mu)}[t]$, and set $\mu\leftarrow\mu+1$;
\UNTIL{Relative change of $\mathcal{L}_{\mathbf F}$ is no larger than $\epsilon_{1}$ or $\mu\geq N_{1}^{\max}$.}
\STATE \textbf{Return}: $\bar{\mathbf F}^{(\mu)}[t]$.
\end{algorithmic}
\vspace{-0.1cm}
\end{algorithm}

\vspace{-0.1cm}
\subsubsection{Update of $\mathcal{V}$}

For fixed $\mathcal{F}^{(\nu,n+1)}$ and $\mathcal{W}^{(\nu,n+1)}$, the update of $\mathcal{V}$ at slot $t$ decomposes into $M_t$ independent subproblems:
\begin{align} \label{P_V}
\min_{\mathbf{V}_{m_t}[t] } \quad   \sum_{i \in \mathcal{I}} \big\| \mathbf{v}_{m_t,i}[t] - \mathbf{x}_{m_t,i}^{(\nu,n)}[t]\big\|_2^2,
\quad \text{s.t.}\quad  \eqref{cons:power_V}.
\end{align}
where $\mathbf{x}_{m_t,i}^{(\nu,n)}[t] = \mathbf{F}_{m_t}^{(\nu,n+1)}[t] \mathbf{w}_{m_t,i}^{(\nu,n+1)}[t] - \rho^{(\nu)}[t] \mathbf{Y}_{m_t,i}^{(\nu)}[t]$.
Problem \eqref{P_V} is a standard Euclidean projection onto a Frobenius-norm ball~\cite{boyd2004convex}.
To satisfy the power constraint \eqref{cons:power_V}, the optimal solution $\mathbf{v}_{m_t,i}^{\star}[t]$ for all $i\in \mathcal{I}$ and $m_t \in \mathcal{M}_t$ is obtained via the following scaling operation:
\begin{equation}\label{eq:V_update}
\mathbf{v}_{m_t,i}^{\star}[t] = \mathbf{x}_{m_t,i}^{(\nu,n)}[t] \cdot \min \left\{ \frac{\sqrt{P_{m_t}}}{\sqrt{\sum_{j \in \mathcal{I}} \|\mathbf{x}_{m_t,j}^{(\nu,n)}[t]\|_2^2}}, 1 \right\}.
\end{equation}

\vspace{-0.1cm}
\subsubsection{Update of $\mathcal{Z}$}

For fixed $\mathcal{Q}^{(\nu,n)}$, $\mathcal{F}^{(\nu,n+1)}$, and $\mathcal{W}^{(\nu,n+1)}$, the subproblem of $\mathcal{Z}$ is given by
\begin{equation}\label{P_Z}
\min_{\mathbf{Z}[t]} \quad  \|\mathbf{Z}[t] - \mathbf{\Omega}^{(\nu,n)}[t] \|_F^2,
\quad \text{s.t.} \quad  \eqref{cons:snr_Z},
\end{equation}
where $\mathbf{\Omega}^{(\nu,n)}[t] = \bar{\mathbf{A}}^{(\nu,n)}[t] \bar{\mathbf{F}}^{(\nu,n+1)}[t] \bar{\mathbf{W}}^{(\nu,n+1)}[t] - \rho^{(\nu)}[t] \allowbreak \cdot \mathbf{T}^{(\nu)}[t]$.
Constraint \eqref{cons:snr_Z} defines the exterior of a Frobenius-norm ball and is therefore nonconvex.

To resolve this, the Majorization-Minimization (MM) framework is employed.
Since $g(\mathbf{Z})=\|\mathbf{Z}\|_F^2$ is convex, its first-order approximation at $\mathbf{Z}^{(\mu)}[t]$ provides a global lower bound.
Hence, a convex surrogate feasible region defined by the following half-space is constructed:
\begin{equation}
\Re\{ \langle \mathbf{Z}^{(\mu)}[t], \mathbf{Z}[t] \rangle \} \ge \gamma_{\mathrm{sen}}',
\end{equation}
where $\gamma_{\mathrm{sen}}' = \frac{1}{2}(\gamma_{\mathrm{sen}} \sigma_{n}^2  + \|\mathbf{Z}^{(\mu)}[t]\|_F^2)$.
Consequently, the subproblem in the $\mu$-th iteration becomes:
\begin{align}\label{prob:Z_surrogate}
\min_{\mathbf{Z}[t]} \ & \|\mathbf{Z}[t] - \mathbf{\Omega}^{(\nu,n)}[t] \|_F^2, \ \! \text{s.t.}  \ \Re\{ \!\langle \mathbf{Z}^{(\mu)}[t], \mathbf{Z}[t] \rangle \! \} \! \ge\!  \gamma_{\mathrm{sen}}'.
\end{align}
This reformulated problem is equivalent to the Euclidean projection of $\mathbf{\Omega}^{(\nu,n)}[t]$ onto a closed half-space~\cite{boyd2004convex}.
If $\mathbf{\Omega}^{(\nu,n)}[t]$ satisfies the half-space constraint in \eqref{prob:Z_surrogate}, it is the solution; otherwise, the update lies on the boundary hyperplane.
The closed-form update rule is thus given by:
\begin{equation}\label{eq:Z_update}
\mathbf{Z}^{(\mu+1)}\![t] \!=\! \mathbf{\Omega}^{(\nu,n)}\![t] + \frac{[\gamma_{\mathrm{sen}}' \!-\! \Re \{ \langle \mathbf{Z}^{(\mu)}\![t], \mathbf{\Omega}^{(\nu,n)}\![t] \rangle \}]^+}{\|\mathbf{Z}^{(\mu)}\![t]\|_F^2} \mathbf{Z}^{(\mu)}\![t],
\end{equation}
where $[x]^+ = \max(0, x)$.
For the current PDD iteration, $\mathbf Z^{(\nu,n+1)}[t]$ is obtained by iterating the closed-form projection in \eqref{eq:Z_update} until convergence.

\subsubsection{Optimization of $\mathcal{P}$}

For fixed $\mathcal{Q}^{(\nu,n)}$, $\mathcal{F}^{(\nu,n+1)}$, and $\mathcal{W}^{(\nu,n+1)}$, the update of $\mathcal{P}$ is also separable over time slots. For slot $t$, it reduces to
\begin{equation} \label{P_P}
\max_{\mathbf{P}[t]} \ \frac{1}{T}\sum_{k=1}^K \omega_k R_k^{(c)}(\mathbf{p}_k[t])
- \frac{1}{2\rho^{(\nu)}[t]}\big\|\mathbf{P}[t] - \mathbf{\Psi}^{(\nu,n)}[t] \big\|_F^2,
\end{equation}
where $\mathbf{\Psi}^{(\nu,n)}[t] = (\bar{\mathbf{H}}^{(\nu,n)}[t])^H \bar{\mathbf{F}}^{(\nu,n+1)}[t]\bar{\mathbf{W}}^{(\nu,n+1)}[t] - \rho^{(\nu)}[t]\mathbf{U}^{(\nu)}[t]$.

The non-convexity of \eqref{P_P} comes from the rate term $R_k^{(c)}(\mathbf{p}_k[t])$. 
To handle this difficulty, \textbf{Lemma~\ref{Lemma_P}} constructs a locally tight concave lower bound for $R_k^{(c)}(\mathbf{p}_k[t])$ by using the quadratic transform~\cite{8314727}.

\begin{lemma}\label{Lemma_P}
For any feasible $\mathbf{p}_k[t]$, the rate function $R_k^{(c)}(\mathbf{p}_k[t])$ admits the following locally tight concave lower bound at $\mathbf{p}_{k}^{(\mu)}[t]$:
\begin{align}\label{P_transfer}
&R_k^{(c)}(\mathbf{p}_k[t])
\geq \underline{R}^{(c)}_k(\mathbf{p}_k[t], \mathbf{p}_{k}^{(\mu)}[t]) \nonumber \\
& \triangleq  c_{k}^{(\mu)}[t] \sum_{i\in\mathcal{I}} |p_{k,i}[t]|^2  +\sum_{i\in\mathcal{I}} \Re\big\{(d_{k,i}^{(\mu)}[t])^{*} p_{k,i}[t]\big\} +e_{k}^{(\mu)}[t],
\end{align}
which satisfies the following first-order consistency conditions:
\begin{subequations}
\begin{align}
&R^{(c)}_k(\mathbf{p}_{k}^{(\mu)}[t]) = \underline{R}_k^{(c)}(\mathbf{p}_{k}^{(\mu)}[t], \mathbf{p}_{k}^{(\mu)}[t]), \label{cond:value}\\
& \nabla_{\mathbf{p}_k} R_k^{(c)}(\mathbf{p}_k) \big|_{\mathbf{p}_k = \mathbf{p}_k^{(\mu)}} =  \nabla_{\mathbf{p}_k} \underline{R}_k^{(c)}(\mathbf{p}_k, \mathbf{p}_k^{(\mu)}) \big|_{\mathbf{p}_k = \mathbf{p}_k^{(\mu)}} \label{cond:grad}
\end{align}
\end{subequations}

The coefficients are determined by the local iterate $\mathbf{p}_{k}^{(\mu)}[t]$ as follows:
\begin{align}
c_{k}^{(\mu)}[t]&=-\frac{|p_{k,k}^{(\mu)}[t]|^2}{ \alpha_k^{(\mu)}[t] \beta_k^{(\mu)}[t] \ln 2}, \label{eq:c_coeff} \\
d_{k,i}^{(\mu)}[t] &=
\begin{cases}
\frac{2p_{k,k}^{(\mu)}[t]}{ \alpha_k^{(\mu)}[t]\ln 2}, & i = k,\\
0 , & \text{otherwise},
\end{cases} \label{eq:d_coeff}
\end{align}
where $\alpha_k^{(\mu)}[t]=\sum_{i\in\mathcal{I}\setminus\{k\}} |p_{k,i}^{(\mu)}[t]|^2+\sigma_k^2$, $\beta_k^{(\mu)}[t] = \alpha_k^{(\mu)}[t] + |p_{k,k}^{(\mu)}[t]|^2$, and $e_{k}^{(\mu)}[t]$ is constant with respect to $\mathbf{p}_{k}[t]$.
\end{lemma}

\begin{IEEEproof}
See Appendix~\ref{Proof_Lemma_P}.
\end{IEEEproof}

By substituting the surrogate function $\underline{R}^{(c)}_k$ into the objective \eqref{P_P}, the subproblem in the inner iteration is transformed into a strictly concave quadratic program that can be decomposed into element-wise updates.
The first-order optimality condition gives the closed-form update for each element $p_{k,i}[t]$:
\begin{equation}\label{eq:p_update}
p_{k,i}^{(\mu+1)}[t] = \frac{\frac{\omega_k}{T} d_{k,i}^{(\mu)}[t] + \big(\rho^{(\nu)}[t]\big)^{-1} [\mathbf{\Psi}^{(\nu,n)}[t]]_{k,i} }{ \big(\rho^{(\nu)}[t]\big)^{-1} - 2\frac{\omega_k}{T} c_{k}^{(\mu)}[t]}.
\end{equation}
Starting from $\mathbf P^{(0)}[t]=\mathbf P^{(\nu,n)}[t]$, the auxiliary variable $\mathbf P[t]$ is updated by repeatedly constructing the locally tight concave surrogate in Lemma~\ref{Lemma_P} and applying the closed-form update in \eqref{eq:p_update} until the subproblem objective converges.

\subsubsection{Update of $\mathcal{Q}$}

Given the updated auxiliary variables and beamforming matrices
$\mathcal{P}^{(\nu,n+1)}$, $\mathcal{Z}^{(\nu,n+1)}$,
$\mathcal{F}^{(\nu,n+1)}$, and $\mathcal{W}^{(\nu,n+1)}$,
the trajectory subproblem is given by
\begin{equation}\label{P_q}
\begin{aligned}
\min_{\mathcal{Q}} \quad &
\sum_{t=1}^{T} L_q\big(\bar{\mathbf q}[t]\big)\\
\text{s.t.}\quad &
\eqref{P1_Position1},\ \eqref{P1_PositionT},\
\eqref{P1_dist},\ \eqref{P1_velocity},\ \eqref{P1_area},
\end{aligned}
\end{equation}
where the objective is
$
L_q\big(\bar{\mathbf q}[t]\big)
=
\left\|
\bar{\mathbf H}^H\big(\bar{\mathbf q}[t]\big)
\bar{\mathbf F}^{(\nu,n+1)}[t]
\bar{\mathbf W}^{(\nu,n+1)}[t]
-
\mathbf\Gamma^{(\nu,n+1)}[t]
\right\|_F^2
+
\left\|
\bar{\mathbf A}\big(\bar{\mathbf q}[t]\big)
\bar{\mathbf F}^{(\nu,n+1)}[t]
\bar{\mathbf W}^{(\nu,n+1)}[t]
-
\mathbf\Lambda^{(\nu,n+1)}[t]
\right\|_F^2.
$

Problem \eqref{P_q} is a smooth but non-convex constrained problem, due to the trajectory-dependent communication and sensing matrices and the non-convex collision-avoidance constraints. A trust-region-based successive convex approximation (SCA) method is adopted. 
At the $\mu$-th SCA iteration, the objective is approximated by its first-order model around the current feasible trajectory $\bar{\mathbf q}^{(\mu)}[t]$:
\begin{equation} \label{eq:f_hat}
\begin{aligned}
\hat{L}_q\big(\bar{\mathbf q}[t]\big)
\!\!=\!\!
L_q\big(\bar{\mathbf q}^{(\mu)}[t]\big)
\!\!+\!\!
\nabla_{\bar{\mathbf q}[t]}L_q\big(\bar{\mathbf q}^{(\mu)}[t]\big)^T
\!\!\!\left(
\bar{\mathbf q}[t]-\bar{\mathbf q}^{(\mu)}[t]
\right).
\end{aligned}
\end{equation}
The gradient
$\nabla_{\bar{\mathbf q}[t]}L_q\big(\bar{\mathbf q}^{(\mu)}[t]\big)$
is obtained by applying the chain rule to the communication and sensing residuals.
The closed-form expression with respect to the coordinate $q_m^w[t]$, $w\in\{x,y\}$, is shown in \eqref{eq:grad_total} at the top of the next page.

\begin{figure*}[!t]
\small
\medmuskip=3mu plus 2mu minus 3mu\relax
\thickmuskip=4mu plus 5mu\relax
\begin{align} \label{eq:grad_total}
&\!\frac{\partial L_q\big(\bar{\mathbf q}[t]\big)}
{\partial q_m^w[t]}
=2\Re\Bigg\{
\mathbb{I}(m\in\mathcal M_t)
\sum_{k\in\mathcal K}\sum_{i\in\mathcal I}
\left(
\frac{\partial \mathbf h_{m,k}[t]}
{\partial q_m^w[t]}
\right)^H
\mathbf F_m^{(\nu,n+1)}[t]
\mathbf w_{m,i}^{(\nu,n+1)}[t]
\left(
\bar{\mathbf h}_k^H[t]
\bar{\mathbf F}^{(\nu,n+1)}[t]
\bar{\mathbf w}_i^{(\nu,n+1)}[t]
-
[\mathbf\Gamma^{(\nu,n+1)}[t]]_{k,i}
\right)^*
\nonumber\\
&+\!
\mathbb{I}(m\in\mathcal M_t)
\sqrt{\frac{\lambda^2\sigma_{\mathrm{RCS}}^2}{(4\pi)^3}}
\operatorname{Tr}\Bigg(
\left[
\bar{\mathbf A}\big(\bar{\mathbf q}[t]\big)
\bar{\mathbf F}^{(\nu,n+1)}[t]
\bar{\mathbf W}^{(\nu,n+1)}[t]
-
\mathbf\Lambda^{(\nu,n+1)}[t]
\right]^H
\bar{\mathbf a}_r[t]
\left(
\frac{\partial \tilde{\mathbf a}_{m,s}[t]}
{\partial q_m^w[t]}
\right)^H
\mathbf F_m^{(\nu,n+1)}[t]
\mathbf W_m^{(\nu,n+1)}[t]
\Bigg)
\nonumber\\
&+\!
\mathbb{I}(m\in\mathcal M_r)
\sqrt{\frac{\lambda^2\sigma_{\mathrm{RCS}}^2}{(4\pi)^3}}
\operatorname{Tr}\!\Bigg(\!
\!\left[\!
\sqrt{\frac{\lambda^2\sigma_{\mathrm{RCS}}^2}{(4\pi)^3}}
\tilde{\mathbf a}_{m,s}[t]
\bar{\mathbf a}_t^H[t]
\bar{\mathbf F}^{(\nu,n+1)}[t]
\bar{\mathbf W}^{(\nu,n+1)}[t]
\!-\!
[\mathbf\Lambda^{(\nu,n+1)}[t]]_m^{(r)}
\!\right]^H\!\!\!\!\!
\frac{\partial \tilde{\mathbf a}_{m,s}[t]}
{\partial q_m^w[t]}
\bar{\mathbf a}_t^H[t]
\bar{\mathbf F}^{(\nu,n+1)}[t]
\bar{\mathbf W}^{(\nu,n+1)}[t]
\!\Bigg)\!
\!\Bigg\}.
\end{align}
\hrulefill
\vspace*{4pt}
\end{figure*}

In \eqref{eq:grad_total},
$\mathbf W_m^{(\nu,n+1)}[t]
=[\mathbf w_{m,1}^{(\nu,n+1)}[t],\ldots,
\mathbf w_{m,|\mathcal I|}^{(\nu,n+1)}[t]]
\in\mathbb C^{N_{\mathrm{RF}}\times|\mathcal I|}$
denotes the aggregate digital beamforming matrix of Tx UAV $m$, and
$[\mathbf\Lambda^{(\nu,n+1)}[t]]_m^{(r)}
\in\mathbb C^{N_r\times|\mathcal I|}$
denotes the row block of $\mathbf\Lambda^{(\nu,n+1)}[t]$ associated with Rx UAV $m$.
The term
$\bar{\mathbf a}_t^H[t]\bar{\mathbf F}^{(\nu,n+1)}[t]
\bar{\mathbf W}^{(\nu,n+1)}[t]$
is the transmit-side sensing signal projected onto the stacked transmit steering vector.

The partial derivatives of the channel vector and the normalized steering vector are given by
\begin{align}
\frac{\partial \mathbf h_{m,k}[t]}
{\partial q_m^w[t]}
&=
\!-\frac{q_m^w[t]-g_k^w[t]}{d_{m,k}^2[t]}
\!\left(
\mathbf I_{N_t}\!\!
+\jmath\frac{2\pi d H}{\lambda d_{m,k}[t]}\mathbf L_t
\right)\!
\mathbf h_{m,k}[t], \label{eq:dh_dq}\\
\frac{\partial \tilde{\mathbf a}_{m,s}[t]}
{\partial q_m^w[t]}
&=
\!-\frac{q_m^w[t]-t_s^w[t]}{d_{m,s}^2[t]}
\!\left(
\mathbf I_{N_m}\!\!
+\jmath\frac{2\pi d H}{\lambda d_{m,s}[t]}\mathbf L_m
\right)\!
\tilde{\mathbf a}_{m,s}[t], \label{eq:da_dq}
\end{align}
where $\mathbf L_m=\operatorname{diag}(0,1,\ldots,N_m-1)$, with $N_m=N_t$ for $m\in\mathcal M_t$ and $N_m=N_r$ for $m\in\mathcal M_r$.

The non-convex constraint \eqref{P1_dist} is handled by the first-order approximation of the convex function
$\|\mathbf q_m[t]-\mathbf q_{m'}[t]\|_2^2$.
Specifically, at $\{\mathbf q_m^{(\mu)}[t]\}$, impose
\begin{multline}\label{eq:dist_constraint_approx}
2\big(\mathbf q_m^{(\mu)}[t]-\mathbf q_{m'}^{(\mu)}[t]\big)^T
\big(\mathbf q_m[t]-\mathbf q_{m'}[t]\big)\\
-\left\|\mathbf q_m^{(\mu)}[t]-\mathbf q_{m'}^{(\mu)}[t]\right\|_2^2
\ge d_{\min}^2,\quad \forall m \neq m',\ t.
\end{multline}

To control the accuracy of the local approximation, impose the trust-region constraint
\begin{equation}\label{cons:trust_region}
\left\|
\mathbf q_m[t]-\mathbf q_m^{(\mu)}[t]
\right\|_2
\le \Delta_\mu,
\quad \forall m\in\mathcal M,\ \forall t,
\end{equation}
where $\Delta_\mu$ is the trust-region radius.
Substituting \eqref{eq:f_hat} and \eqref{eq:dist_constraint_approx} into \eqref{P_q}, the trajectory at the $\mu$-th SCA iteration is obtained from the following convex problem:
\begin{equation} \label{eq:SCA_q}
\begin{aligned}
\widetilde{\mathcal Q}^{(\mu)}
=
\arg\min_{\mathcal Q}\quad &
\sum_{t=1}^{T}
\hat{L}_q\big(\bar{\mathbf q}[t]\big)\\
\mathrm{s.t.}\quad &
\eqref{P1_Position1},\ \eqref{P1_PositionT},\
\eqref{P1_velocity},\ \eqref{P1_area},\
\eqref{eq:dist_constraint_approx},\ \eqref{cons:trust_region}.
\end{aligned}
\end{equation}
After the above approximations, the trajectory optimization becomes a convex subproblem, which is solved using CVX~\cite{grant2014cvx}.

\begin{bodytextblock}
Define $\mathcal J_{\mathbf q}(\mathcal Q)=\sum_{t=1}^{T}L_q(\bar{\mathbf q}[t])$.
A trust-region acceptance rule is adopted for the trajectory update. Specifically, the candidate trajectory $\widetilde{\mathcal Q}^{(\mu)}$ obtained from \eqref{eq:SCA_q} is accepted if
$\mathcal J_{\mathbf q}(\widetilde{\mathcal Q}^{(\mu)})\leq
\mathcal J_{\mathbf q}(\mathcal Q^{(\mu)})$; otherwise, the trust-region radius is reduced as
$\Delta_\mu\leftarrow\beta_q\Delta_\mu$, with $\beta_q\in(0,1)$, and \eqref{eq:SCA_q} is solved again. This procedure is summarized in \textbf{Algorithm~\ref{alg:q_update}}.
\end{bodytextblock}

\begin{algorithm}[!ht]
\footnotesize
\caption[Trust-Region SCA Trajectory Update]{Trust-Region SCA Trajectory Update for \eqref{P_q}}
\label{alg:q_update}
\begin{algorithmic}[1]
\STATE \textbf{Initialize}: $\mu=0$, $\mathcal Q^{(0)}=\mathcal Q^{(\nu,n)}$, trust-region radius $\Delta_0>0$, shrinking factor $\beta_q\in(0,1)$, and tolerances $\{\epsilon_2,N_2^{\max}\}$.
\REPEAT
    \STATE Compute $\nabla_{\bar{\mathbf q}}L_q(\bar{\mathbf q}^{(\mu)})$ via \eqref{eq:grad_total};
    \STATE Set $\Delta_\mu=\Delta_0$ and solve \eqref{eq:SCA_q} to obtain $\widetilde{\mathcal Q}^{(\mu)}$;
    \WHILE{$\mathcal J_{\mathbf q}(\widetilde{\mathcal Q}^{(\mu)})>\mathcal J_{\mathbf q}(\mathcal Q^{(\mu)})$}
        \STATE $\Delta_\mu\leftarrow\beta_q\Delta_\mu$, and resolve \eqref{eq:SCA_q};
    \ENDWHILE
    \STATE Update $\mathcal Q^{(\mu+1)}=\widetilde{\mathcal Q}^{(\mu)}$;
    \STATE $\mu\leftarrow\mu+1$;
\UNTIL{
$\frac{
|\mathcal J_{\mathbf q}(\mathcal Q^{(\mu)})-\mathcal J_{\mathbf q}(\mathcal Q^{(\mu-1)})|
}{
\max\{1,|\mathcal J_{\mathbf q}(\mathcal Q^{(\mu-1)})|\}
}
\le \epsilon_2$
or $\mu\ge N_2^{\max}$.
}
\STATE \textbf{Return}: $\mathcal Q^{(\mu)}$.
\end{algorithmic}
\vspace{-0.1cm}
\end{algorithm}

\subsection[Overall Solution of Problem P1]{Overall Solution of Problem $\mathbb{P}_1$}
\vspace{-0.08cm}

The PDD-based procedure for solving problem $\mathbb{P}_1$ is outlined in \textbf{Algorithm~\ref{alg:P1_Main}}. 
\bodytextformat{The UAV trajectories are initialized as straight-line trajectories, the hybrid beamformers are constructed from regularized zero-forcing (RZF) solutions, and the auxiliary variables are obtained by projecting the resulting quantities onto their feasible sets.}
To characterize the violation of the equality constraints, define $\mathcal{E}_1^{(\nu)}[t]=\max \{  \| \mathbf{r}_P^{(\nu)}[t] \|_{\infty}, \| \mathbf{r}_Z^{(\nu)}[t] \|_{\infty}, \| \mathbf{r}_V^{(\nu)}[t] \|_{\infty} \}$, where 
\begin{align}
\mathbf{r}^{(\nu)}_P[t] &= \mathbf{P}^{(\nu)}[t] - \big(\bar{\mathbf{H}}^{(\nu)}[t]\big)^H\bar{\mathbf{F}}^{(\nu)}[t]\bar{\mathbf{W}}^{(\nu)}[t], \\
\mathbf{r}^{(\nu)}_Z[t] &= \mathbf{Z}^{(\nu)}[t] - \bar{\mathbf{A}}^{(\nu)}[t]\bar{\mathbf{F}}^{(\nu)}[t]\bar{\mathbf{W}}^{(\nu)}[t], \\
\mathbf{r}^{(\nu)}_V[t] &= \mathbf{V}^{(\nu)}[t] - \bar{\mathbf{F}}^{(\nu)}[t]\bar{\mathbf{W}}^{(\nu)}[t].
\end{align}
Algorithm~\ref{alg:P1_Main} follows a double-loop PDD structure. In the inner loop, the primal blocks ${\mathcal Q,\mathcal F,\mathcal W,\mathcal P,\mathcal V,\mathcal Z}$ are updated sequentially to improve the augmented Lagrangian, whereas in the outer loop the dual variables are updated or the penalty parameter $\rho^{(\nu)}[t]$ is reduced according to the primal residual $\max_t{\mathcal E_1^{(\nu)}[t]}$.

For continuous phase shifters, the $\mathcal W$ and $\mathcal V$ subproblems admit closed-form optimal solutions, while the analog beamformer is updated in a coordinate-wise optimal manner over the feasible phase set. 
The $\mathcal Z$ block is solved through an MM-type inner approximation, and the $\mathcal P$ update is based on the concave lower bound established in Lemma~\ref{Lemma_P}. 
For the trajectory block, a trust-region SCA step is used to obtain a descent update.
Therefore, following the standard PDD convergence argument~\cite{9120361}, every limit point with vanishing primal residuals is a stationary point of the continuous-phase reformulation of $\mathbb P_1$. For discrete phase shifters, the finite-alphabet phase set does not admit a continuous Karush--Kuhn--Tucker (KKT)-type stationarity statement. In this case, Algorithm~\ref{alg:P1_Main} is interpreted as a PDD-based finite-alphabet coordinate-update method, and its convergence behavior is verified numerically.

The digital update in \eqref{eq:W_update} requires the pseudoinverse of an $M_tN_{\mathrm{RF}}\times M_tN_{\mathrm{RF}}$ matrix at each slot, with complexity $\mathcal O\big(T(M_tN_{\mathrm{RF}})^3\big)$. Assuming that Algorithm~\ref{alg:F_update} performs $I_{\mathbf F}$ iterations, the complexity of the analog update is $\mathcal{O}\big(I_{\mathbf F} T M_t^4 N_t^2 N_{\mathrm{RF}}^2\big)$. After the relevant matrix products are formed, the updates of $\mathcal V$, $\mathcal Z$, and $\mathcal P$ require $\mathcal O(T|\mathcal I|M_t N_t)$, $\mathcal O(I_{\mathbf Z}T|\mathcal I|M_rN_r)$, and $\mathcal O(I_{\mathbf P}TK|\mathcal I|)$ operations, respectively, where $I_{\mathbf Z}$ and $I_{\mathbf P}$ denote the iteration counts of the projection and MM updates. Assuming that Algorithm~\ref{alg:q_update} performs $I_{\mathbf Q}$ SCA iterations, the trajectory update complexity is $\mathcal O(I_{\mathbf Q}(2MT)^{3.5})$. Therefore, the total complexity is obtained by multiplying the sum of all update complexities by $I_{\mathrm{out}}^{\mathrm{WSR}}I_{\mathrm{in}}^{\mathrm{WSR}}$.

\begin{algorithm}[!ht]
\footnotesize
\caption[PDD Algorithm for P1]{PDD Algorithm for $\mathbb{P}_1$}\label{alg:P1_Main}
\vspace{-0.1cm}
\begin{algorithmic}[1]
\STATE \textbf{Initialize}: $\{\mathcal Q,\mathcal F,\mathcal W,\mathcal P,\mathcal V,\mathcal Z\}^{(0)}$, $\{\mathbf U,\mathbf Y,\mathbf T\}^{(0)}$, $\nu=0$, $\{\rho^{(\nu)}[t]\}=\rho^{(0)}$, and $\{\xi, \eta, \epsilon_3, \epsilon_4, N_{3}^{\max}, N_{4}^{\max}\}$.
\REPEAT
    \STATE  $n \leftarrow 0$;
    \REPEAT
        \STATE Update $\mathcal W$ by \eqref{eq:W_update} and update $\mathcal F$ by Algorithm~\ref{alg:F_update};
        \STATE Update $\mathcal V$ by \eqref{eq:V_update}, update $\mathcal Z$ by the projection in \eqref{eq:Z_update}, update $\mathcal P$ by \eqref{eq:p_update}, and update $\mathcal Q$ by Algorithm~\ref{alg:q_update};
        \STATE $n \leftarrow n + 1$;
    \UNTIL{$|\mathcal{L}_A^{(\nu,n)} -\mathcal{L}_A^{(\nu,n-1)}| / | \mathcal{L}_A^{(\nu,n)} | \leq \epsilon_{3}$ or $n \geq N_{3}^{\max}$;}

    \IF{$\max_t\{\mathcal{E}_1^{(\nu)}[t]\} \leq \eta$}
        \STATE $\{\mathbf U,\mathbf Y,\mathbf T\}^{(\nu+1)}[t] = \{\mathbf U,\mathbf Y,\mathbf T\}^{(\nu)}[t] + \frac{1}{\rho^{(\nu)}[t]} \{\mathbf r_P, \mathbf r_V, \mathbf r_Z \}^{(\nu)}[t], \forall t$;
        \STATE $\rho^{(\nu+1)}[t] \leftarrow \rho^{(\nu)}[t], \forall t$;
    \ELSE
        \STATE $\{\mathbf U,\mathbf Y,\mathbf T\}^{(\nu+1)}[t] \leftarrow \{\mathbf U,\mathbf Y,\mathbf T\}^{(\nu)}[t]$ and $\rho^{(\nu+1)}[t] \leftarrow \xi \rho^{(\nu)}[t], \forall t$;
    \ENDIF
    \STATE $\nu \leftarrow \nu + 1$;
\UNTIL{$ \max_t \{\mathcal{E}_1^{(\nu)}[t]\} \le \epsilon_4$ or $\nu \geq N_{4}^{\max}$.}
\end{algorithmic}
\vspace{-0.1cm}
\end{algorithm}

\section{Joint MMF Hybrid Beamforming and Trajectory Design}
\vspace{-0.08cm}

\subsection[Transformation of Problem P2]{Transformation of Problem $\mathbb{P}_2$}
\vspace{-0.08cm}

The MMF objective is non-smooth because of the minimum-rate operator, while the average-rate expressions remain coupled with the hybrid beamformers and UAV trajectories. Introduce an auxiliary variable $r$ and rewrite \eqref{P2} as the equivalent smooth problem:
\begin{align}
\mathbb{P}_5\ & \max_{\mathcal{Q},\mathcal{F},\mathcal{W}, r} \  r \nonumber \\
\text{s.t.} & \
 \eqref{P1_power},\ \eqref{P1_SNRs},\ \eqref{P1_F},\ \eqref{P1_Position1},\ \eqref{P1_PositionT},\ \eqref{P1_dist},\ \eqref{P1_velocity},\ \eqref{P1_area}, \nonumber\\
& \frac{1}{T} \sum_{t=1}^T R_k^{(c)}\big(\bar{\mathbf{q}}[t], \bar{\mathbf{F}}[t], \bar{\mathbf{W}}[t]\big) \ge r, \ \forall k \in \mathcal{K}. \label{eq:smooth_rate}
\end{align}
Although this transformation removes the minimum operator, the rate constraint \eqref{eq:smooth_rate} still involves trajectory-dependent channels and products of analog and digital beamformers. To facilitate the MMF reformulation, introduce the auxiliary vector $\bar{\mathbf r}=[\bar r_1,\ldots,\bar r_K]^T$, which is constrained by the users' average rates, together with the previously defined variables in \eqref{aux:P}-\eqref{aux:Z}.
\begin{equation} \label{eq:aux_r_bar}
\bar{r}_k = r, \quad \forall k \in \mathcal{K}.
\end{equation}
The rate constraint \eqref{eq:smooth_rate} can then be written as:
\begin{equation} \label{eq:transformed_rate_cons}
\bar{r}_k - \frac{1}{T} \sum_{t=1}^T R_k^{(c)}\big(\mathbf{p}_k[t]\big) \le 0, \quad \forall k \in \mathcal{K}.
\end{equation}
The MMF problem is then equivalently reformulated as:
\begin{align}\label{P2_reformulated}
\mathbb{P}_6 \quad \max_{\mathbf{\Omega}} \quad & r \\
\text{s.t.} \quad & \eqref{P1_F}, \ \eqref{P1_Position1}, \ \eqref{P1_PositionT}, \ \eqref{P1_dist}, \ \eqref{P1_velocity}, \ \eqref{P1_area}, \nonumber\\
& \eqref{aux:P}, \ \eqref{aux:V}, \ \eqref{aux:Z}, \ \eqref{cons:power_V}, \ \eqref{cons:snr_Z}, \ \eqref{eq:aux_r_bar}, \ \eqref{eq:transformed_rate_cons}, \nonumber
\end{align}
where $\mathbf{\Omega} \triangleq \{\mathcal{Q}, \mathcal{F}, \mathcal{W}, \mathcal{P}, \mathcal{V}, \mathcal{Z}, \bar{\mathbf{r}}, r\}$. The main coupling in $\mathbb{P}_6$ is now confined to \eqref{aux:P}, \eqref{aux:V}, \eqref{aux:Z}, and \eqref{eq:aux_r_bar}. Therefore, PDD is applied to $\mathbb{P}_6$, leading to the following AL problem:
\begin{align}
\mathbb{P}_7 \ & \max_{\mathbf{\Omega}} \quad \mathcal{L}_M(\mathbf{\Omega}) = r - \frac{1}{2\rho} \big\| \bar{\mathbf{r}} - r\mathbf{1}_K + \rho \mathbf{v} \big\|_2^2 \nonumber \\
& - \frac{1}{2\rho} \sum_{t=1}^T \big\| \mathbf{P}[t] - \bar{\mathbf{H}}^H[t]\bar{\mathbf{F}}[t]\bar{\mathbf{W}}[t] + \rho \mathbf{U}[t] \big\|_F^2 \nonumber \\
& - \frac{1}{2\rho} \sum_{t=1}^T \big\| \mathbf{V}[t] - \bar{\mathbf{F}}[t]\bar{\mathbf{W}}[t] + \rho \mathbf{Y}[t] \big\|_F^2 \nonumber \\
& - \frac{1}{2\rho} \sum_{t=1}^T \big\| \mathbf{Z}[t] - \bar{\mathbf{A}}[t]\bar{\mathbf{F}}[t]\bar{\mathbf{W}}[t] + \rho \mathbf{T}[t] \big\|_F^2 \label{eq:AL_MMF_Expr} \\
\text{s.t.} \ & \eqref{P1_F},\ \eqref{P1_Position1},\ \eqref{P1_PositionT},\ \eqref{P1_dist},\ \eqref{P1_velocity},\ \eqref{P1_area}, \nonumber\\
&\eqref{cons:power_V},\ \eqref{cons:snr_Z},\ \eqref{eq:transformed_rate_cons}. \nonumber
\end{align}
where $\mathbf{v}=[v_1,\dots,v_K]^T$ is the dual variable for \eqref{eq:aux_r_bar}, and $\{\mathbf{U}[t],\mathbf{Y}[t],\mathbf{T}[t]\}_{t=1}^T$ are the dual variables for \eqref{aux:P}-\eqref{aux:Z}. The variables in $\mathbb{P}_7$ admit a block structure, which enables an efficient inner-loop iteration based on BSUM.

\subsection[Solving the AL Problem P7]{Solving the AL Problem $\mathbb{P}_7$}
\vspace{-0.08cm}\label{SolveP7}

The transformed AL problem $\mathbb{P}_7$ is solved by a BCD-type inner loop. The main blocks admit closed-form or low-dimensional updates, as detailed below.

\subsubsection{Optimization of $r$}

For fixed $\mathcal{Q}^{(\nu,n)}$, $\mathcal{P}^{(\nu,n)}$, $\mathcal{V}^{(\nu,n)}$, $\mathcal{F}^{(\nu,n)}$, $\mathcal{W}^{(\nu,n)}$, $\mathcal{Z}^{(\nu,n)}$, $\bar{\mathbf{r}}^{(\nu,n)}$, and dual variables, the update of $r$ reduces to:
\begin{equation} \label{P_r}
\max_{r} \quad r - \frac{1}{2\rho} \sum_{k=1}^K (\bar{r}_{k}^{(\nu,n)}- r + \rho v_{k}^{(\nu)})^2.
\end{equation}
The first-order optimality condition gives:
\begin{equation}\label{eq:r_update}
r^\star = \frac{1}{K} \left( \sum_{k=1}^K \bar{r}_k^{(\nu,n)} + \rho \Big( 1 + \sum_{k=1}^K v_k^{(\nu)} \Big) \right).
\end{equation}

\subsubsection{Optimization of  $\{\bar{\mathbf{r}}, \mathcal{P}\}$}

Since the auxiliary variables $\bar{\mathbf{r}}$ and $\mathcal{P}$ can be optimized independently for each user, the problem decomposes into $K$ independent subproblems, with the subproblem for user $k \in \mathcal{K}$ given by:
\begin{subequations} \label{P_sub_k}
\begin{align}
\min_{\bar{r}_k, \mathcal{P}_k} \quad & \mathcal{L}_{\mathbf{P}\mathbf{R}}(\bar{r}_k, \mathcal{P}_k) \\
\text{s.t.} \quad & \bar{r}_k - \frac{1}{T}\sum_{t=1}^{T} R_k^{(c)}(\mathbf{p}_k[t]) \leq 0, \label{eq:nonconvex_cons_k}
\end{align}
\end{subequations}
where  $\mathcal{P}_k \triangleq \{\mathbf{p}_k[t]\}_{t=1}^T$ and the objective function $\mathcal{L}_{\mathbf{P}\mathbf{R}}(\bar{r}_k, \mathcal{P}_k)$ is defined as
\begin{align}
\mathcal{L}_{\mathbf{P}\mathbf{R}}(\bar{r}_k, \mathcal{P}_k)
& = ( \bar{r}_k - r^{(\nu,n+1)} + \rho v_k^{(\nu)} )^2 \nonumber \\
&+ \sum_{t=1}^{T} \sum_{i\in\mathcal{I}} \left| p_{k,i}[t] - [\mathbf{\Psi}^{(\nu,n)}[t]]_{k,i} \right|^2.
\end{align}

Problem \eqref{P_sub_k} is non-convex due to the non-convexity of the rate function in \eqref{eq:nonconvex_cons_k} with respect to $\mathbf{p}_k[t]$. The MM method is adopted, where $R_k^{(c)}(\cdot)$ is replaced by the locally tight lower bound $\underline{R}_k^{(c)}(\cdot)$ in Lemma~\ref{Lemma_P}. At the $\mu$-th MM iteration, the convexified subproblem is
\begin{subequations} \label{sub:Pk_rk_convex}
\begin{align}
\min_{\bar{r}_k, \mathcal{P}_k} \quad & \mathcal{L}_{\mathbf{P}\mathbf{R}}(\bar{r}_k, \mathcal{P}_k) \\
\text{s.t.} \quad &  \bar{r}_k - \frac{1}{T}\sum_{t=1}^{T} \underline{R}^{(c)}_k(\mathbf{p}_k[t], \mathbf{p}_{k}^{(\mu)}[t]) \leq 0, \label{eq:constraint_subproblem}
\end{align}
\end{subequations}
The resulting problem is convex, and its optimal solution is characterized in Lemma~\ref{Lemma_KKT_Global}.

\begin{lemma} \label{Lemma_KKT_Global}
The optimal solution $\{\bar{r}_k^\star, \mathbf{p}_k^\star[t]\}$ to the convexified subproblem \eqref{sub:Pk_rk_convex} is determined by the optimal dual variable $\zeta^\star \geq 0$ as follows:
\begin{align}
\bar{r}_k^\star(\zeta^\star) &= r^{(\nu,n+1)} - \rho v_k^{(\nu)} - \frac{\zeta^\star}{2}, \label{sol:r_final_global} \\
p_{k,i}^\star(t,\zeta^\star) &= \frac{ [\mathbf{\Psi}^{(\nu,n)}[t]]_{k,i} + \frac{\zeta^\star}{2T} d_{k,i}^{(\mu)}[t] }{1 - \frac{\zeta^\star}{T} c_k^{(\mu)}[t]}. \label{sol:p_final_global}
\end{align}

If $\Phi(0)\leq 0$, then $\zeta^\star=0$. Otherwise, $\zeta^\star>0$ is the unique root of the monotonically decreasing function
\begin{equation}
\Phi(\zeta) \triangleq \bar{r}_k^\star(\zeta) - \frac{1}{T}\sum_{t=1}^{T} \underline{R}^{(c)}_k(\mathbf{p}_k^\star(t,\zeta), \mathbf{p}_{k}^{(\mu)}[t]) = 0,
\end{equation}
which can be found by bisection.
\end{lemma}

\begin{IEEEproof}
See Appendix~\ref{Proof_Lemma_KKT_Global}.
\end{IEEEproof}

Starting from $\{\mathcal P_k,\bar r_k\}^{(0)}=\{\mathcal P_k,\bar r_k\}^{(\nu,n)}$, the lower-bound coefficients in Lemma~\ref{Lemma_P} are iteratively updated, $\zeta^\star$ is determined by bisection when required, and $\{\mathbf p_k[t]\}_{t=1}^{T}$ and $\bar r_k$ are updated according to Lemma~\ref{Lemma_KKT_Global}. The $K$ user-specific subproblems can be solved in parallel.

\subsubsection{Optimization of $\{\mathcal{W}, \mathcal{F}, \mathcal{V}, \mathcal{Z}, \mathcal{Q}\}$}

With $\{\bar{\mathbf{r}}, \mathbf{P}, r\}$ fixed, the remaining blocks $\{\mathcal{W}, \mathcal{F}, \mathcal{V}, \mathcal{Z}, \mathcal{Q}\}$ have the same AL structure as in the WSR design in Section~\ref{SolveP4}. Hence, $\mathcal{W}$, $\mathcal{V}$, and $\mathcal{Z}$ are updated by \eqref{eq:W_update}, \eqref{eq:V_update}, and \eqref{eq:Z_update}, respectively, $\mathcal{F}$ is updated by Algorithm~\ref{alg:F_update}, and $\mathcal{Q}$ is updated by Algorithm~\ref{alg:q_update}. The details follow Section~\ref{sec:wsr_block_updates} and are omitted for brevity.

\subsection[Overall Solution of Problem P2]{Overall Solution of Problem $\mathbb{P}_2$}

The procedure for solving problem $\mathbb{P}_2$ is summarized in \textbf{Algorithm~\ref{alg:P2_Main}}. The MMF algorithm uses the same initialization strategy as Algorithm~\ref{alg:P1_Main}. Define
\begin{equation}
\mathcal{E}_{2}^{(\nu)} = \max \left\{ \max_{t \in \mathcal{T}} \mathcal{E}_1^{(\nu)}[t], \left\| \mathbf{r}_{\bar r}^{(\nu)} \right\|_{\infty} \right\},
\end{equation}
where $\mathbf{r}_{\bar r}^{(\nu)} = \bar{\mathbf{r}}^{(\nu)} - r^{(\nu)} \mathbf{1}_K$, and $\mathcal{E}_1^{(\nu)}[t]$ follows the same definition as in $\mathbb{P}_1$.
The convergence discussion of Algorithm~\ref{alg:P2_Main} follows that of Algorithm~\ref{alg:P1_Main}, with additional auxiliary variables introduced for the MMF objective. 
As $\mathcal E_2^{(\nu)}\to 0$, the auxiliary variables become consistent with the original variables.
The variable $r$ is updated by \eqref{eq:r_update}, whereas ${\mathbf P,\bar{\mathbf r}}$ are obtained by applying the surrogate in Lemma~\ref{Lemma_P} and solving the resulting subproblem via Lemma~\ref{Lemma_KKT_Global}.
The remaining blocks follow the same update principles as in the WSR algorithm. 
Therefore, following the standard PDD convergence argument~\cite{9120361}, every limit point with vanishing primal residuals is a stationary point of the continuous phase shifter reformulation of $\mathbb P_2$. 
For discrete phase shifters, Algorithm~\ref{alg:P2_Main} is viewed as a PDD-based finite-alphabet update method, and the simulation results show stable convergence behavior.

The complexity of Algorithm~\ref{alg:P2_Main} consists of the WSR-related block updates and the MMF-specific updates.
Since the updates of $\mathbf W$, $\mathbf F$, $\mathbf V$, $\mathbf Z$, and $\mathbf Q$ follow the same structure as in Algorithm~\ref{alg:P1_Main}, their complexity is the same as the WSR design.
The additional cost comes from updating the variable $r$ and the auxiliary variables $\{\mathbf P,\bar{\mathbf r}\}$.
The update of $r$ is closed-form with complexity $\mathcal{O}(K)$.
For $\{\mathbf P,\bar{\mathbf r}\}$, the problem is decomposed into $K$ user-specific subproblems, and each subproblem updates the lower bound coefficients over $T$ slots and $|\mathcal I|$ streams.
With $I_{\rm PR}$ inner MM iterations and a fixed number of bisection steps for the scalar dual variable in Lemma~\ref{Lemma_KKT_Global}, the additional complexity is
$
\mathcal{O}\big(I_{\rm out}^{\rm MMF}I_{\rm in}^{\rm MMF}I_{\rm PR}KT|\mathcal I|\big),
$
where $I_{\rm in}^{\rm MMF}$ and $I_{\rm out}^{\rm MMF}$ are the inner and outer loop iteration numbers of the MMF PDD procedure, respectively.

\begin{algorithm}[!ht]
\footnotesize
\caption[PDD Algorithm for P2]{PDD Algorithm for $\mathbb{P}_2$}\label{alg:P2_Main}
\vspace{-0.1cm}
\begin{algorithmic}[1]
\STATE \textbf{Initialize}: $\{\mathcal Q,\mathcal F,\mathcal W,\mathcal P,\mathcal V,\mathcal Z,\bar{\mathbf r},r\}^{(0)}$, $\{\mathbf U,\mathbf Y,\mathbf T,\mathbf v\}^{(0)}$,  $\nu=0$, $\rho^{(\nu)}=\rho^{(0)}$, and $\{\xi,\eta,\epsilon_5,\epsilon_6,N_{5}^{\max},N_{6}^{\max}\}$.
\REPEAT
    \STATE $n \leftarrow 0$;
    \REPEAT
        \STATE Update $r$, $\mathcal W$, and $\mathcal F$ via \eqref{eq:r_update}, \eqref{eq:W_update}, and Algorithm~\ref{alg:F_update}, respectively;
        \STATE Update $\mathcal V$, $\mathcal Z$, $\{\mathcal P,\bar{\mathbf r}\}$, and $\mathcal Q$ via \eqref{eq:V_update}, \eqref{eq:Z_update}, Lemma~\ref{Lemma_KKT_Global}, and Algorithm~\ref{alg:q_update}, respectively;
        \STATE $n \leftarrow n + 1$;
    \UNTIL{$|\mathcal{L}_M^{(\nu,n)} -\mathcal{L}_M^{(\nu,n-1)}| / | \mathcal{L}_M^{(\nu,n)} | \leq \epsilon_{5}$ or $n \geq N_{5}^{\max}$;}
    \IF{$\mathcal{E}_2^{(\nu)} \leq \eta$}
        \STATE $\{\mathbf{U},\mathbf{Y},\mathbf{T}\}^{(\nu+1)}[t] \leftarrow \{\mathbf{U},\mathbf{Y},\mathbf{T}\}^{(\nu)}[t] + \frac{1}{\rho^{(\nu)}} \{\mathbf{r}_P,\mathbf{r}_V,\mathbf{r}_Z\}^{(\nu)}[t], \forall t$, and $\mathbf{v}^{(\nu+1)} \leftarrow \mathbf{v}^{(\nu)} + \frac{1}{\rho^{(\nu)}} \mathbf{r}_{\bar r}^{(\nu)}$;
        \STATE $\rho^{(\nu+1)} \leftarrow \rho^{(\nu)}$;
    \ELSE
        \STATE $\{\mathbf{U},\mathbf{Y},\mathbf{T},\mathbf{v}\}^{(\nu+1)} \leftarrow \{\mathbf{U},\mathbf{Y},\mathbf{T},\mathbf{v}\}^{(\nu)}$ and $\rho^{(\nu+1)} \leftarrow \xi \rho^{(\nu)}$;
    \ENDIF
    \STATE $\nu \leftarrow \nu + 1$;
\UNTIL{$ \mathcal{E}_2^{(\nu)} \le \epsilon_6$ or $\nu \geq N_{6}^{\max}$.}
\end{algorithmic}
\vspace{-0.1cm}
\end{algorithm}

\section{Simulation Results}
\label{sec:simulation}
\vspace{-0.08cm}

\subsection{Simulation Setup}
Consider a low-altitude cell-free ISAC setup deployed over a $200\,\mathrm{m}\times 200\,\mathrm{m}$ horizontal region. 
For each Monte Carlo realization, the users and the sensing locations are randomly generated within the considered horizontal region. The results are averaged over $50$ independent simulations, while the trajectory plots are shown for one representative realization to visualize the UAV movements under the WSR and MMF criteria.

\bodytextformat{Unless otherwise specified, the network contains $4$ UAVs, with $M_t=M_r=2$, and serves $K=7$ users.
The simulations consider one sensing location per slot and use $N_t=N_r=16$.}
The flight altitude is kept at $H=50$ m throughout the mission, which contains $T=30$ slots with slot duration $\delta_t=1$ s.
The mobility settings use a maximum speed of $v_{\max}=20$ m/s, a safety distance of $d_{\min}=10$ m, and an initial trust-region radius of $\Delta_0=2$ m.
The UAVs depart from
$\mathbf{q}_1^{I}=[180,150]^T$,
$\mathbf{q}_2^{I}=[20,50]^T$,
$\mathbf{q}_3^{I}=[180,110]^T$, and
$\mathbf{q}_4^{I}=[20,90]^T$.
They are required to arrive at
$\mathbf{q}_1^{F}=[20,150]^T$,
$\mathbf{q}_2^{F}=[180,50]^T$,
$\mathbf{q}_3^{F}=[20,110]^T$, and
$\mathbf{q}_4^{F}=[180,90]^T$, respectively, by the end of the mission.
\bodytextformat{The carrier frequency is $f_c=1.9$ GHz, consistent with the cell-free multistatic ISAC setting in~\cite{TVTrevBehdad2022}, and $d=\lambda/2$.
The reference gain is set to $\beta_0=-50$ dB~\cite{10529184}.}
The average bistatic RCS is set to $\sigma_{\mathrm{RCS}}^2=1$.
The communication and sensing noise powers are set to $-110$ dBm and $-94$ dBm, respectively.

For the PDD-based algorithms, use $\rho^{(0)}=0.3$, $\xi=0.8$, $\eta=10^{-4}$, $\epsilon_1=\epsilon_2=10^{-4}$, $\epsilon_3=\epsilon_5=10^{-6}$, $\epsilon_4=\epsilon_6=10^{-8}$, and $\omega_k=1/K$. The maximum iteration numbers are set to $N_1^{\max}=N_2^{\max}=20$ and $N_3^{\max}=N_4^{\max}=N_5^{\max}=N_6^{\max}=100$.

\subsection{Benchmark Schemes}

\begin{bodytextblock}
To evaluate the performance of the proposed hybrid beamforming and trajectory design for multi-static ISAC in low-altitude cell-free networks, we compare the proposed designs with the following benchmarks:

\begin{itemize}

\item \textbf{FD Comm-only:}
FD beamforming is adopted under the same transmit-power and mobility constraints, while the sensing SNR constraint is omitted.

\item \textbf{FD ISAC:}
The FD beamformers and UAV trajectories are jointly optimized under the transmit-power, sensing-SNR, and mobility constraints.

\item \textbf{Fixed Traj:}
The hybrid beamformers are optimized under the transmit-power and sensing-SNR constraints, while the UAV trajectories are fixed to their initial straight-line paths.

\item \textbf{Matrix Approximation (MAP):}
An FD solution is first obtained and then heuristically approximated by hybrid beamformers through Euclidean-distance minimization~\cite{8332507}.

\item \textbf{Bi-Static:}
Only Tx UAV~$1$ and Rx UAV~$M_t+1$ are activated for communication and sensing, while all communication users and the other system settings are retained.

\item \textbf{Fixed BS:}
Four stationary terrestrial BSs are deployed at a height of $20$~m along the boundary of the service area.

\end{itemize}
\end{bodytextblock}

\vspace{-0.15cm}
\subsection{Convergence Performance}\label{sec:convergence}
\vspace{-0.05cm}

\begin{figure}[!ht]
\centering
\includegraphics[width=2.35in]{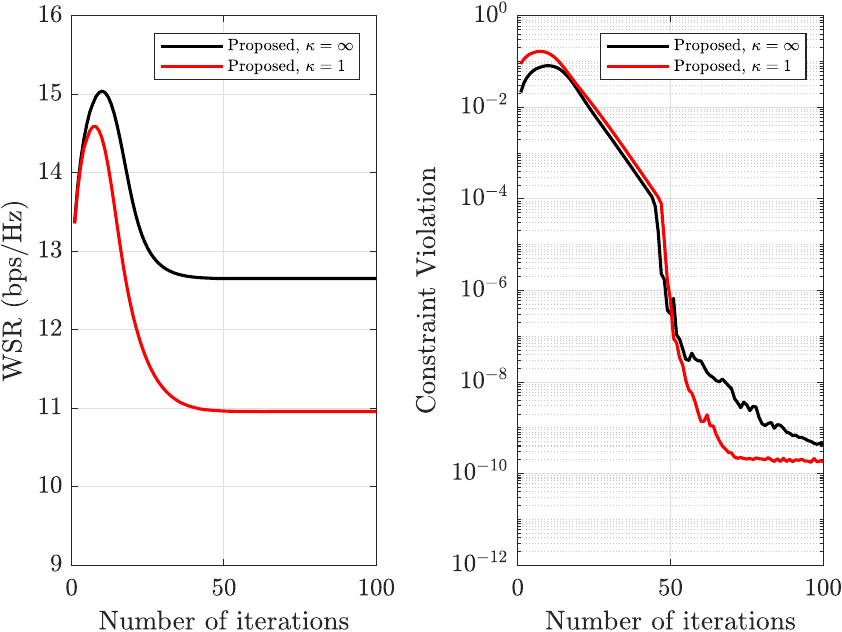}
\caption[Convergence behavior of the WSR algorithm]{Convergence behavior of the WSR algorithm, with $N_{\mathrm{RF}}=8$, $P_{m_t}=20$ dBm, and $\gamma_{\mathrm{sen}}=5$ dB.}
\label{fig_2a}
\end{figure}

\begin{figure}[!ht]
\centering
\includegraphics[width=2.35in]{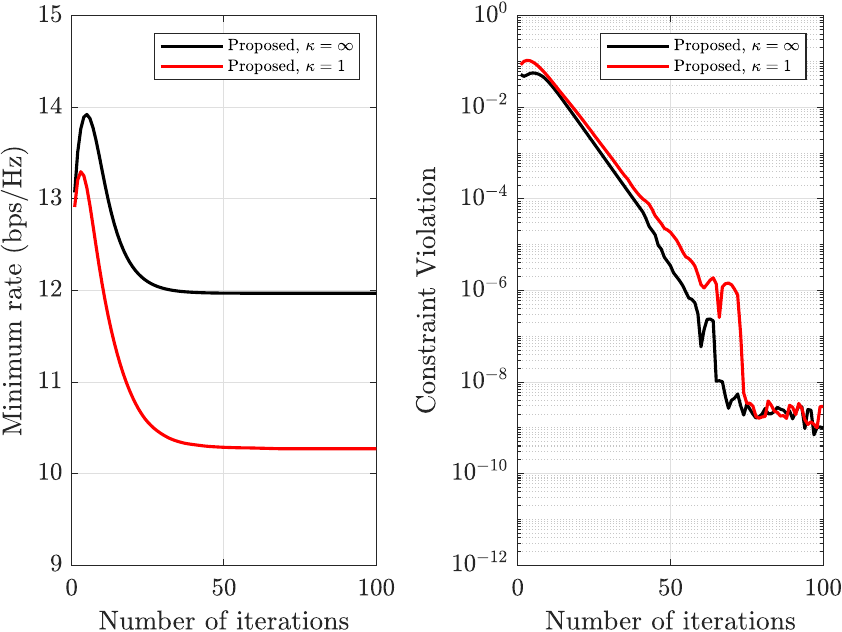}
\caption[Convergence behavior of the MMF algorithm]{Convergence behavior of the MMF algorithm, with $N_{\mathrm{RF}}=8$, $P_{m_t}=20$ dBm, and $\gamma_{\mathrm{sen}}=5$ dB.}
\label{fig_2b}
\end{figure}

Fig.~\ref{fig_2a} and Fig.~\ref{fig_2b} illustrate the convergence behavior of the proposed PDD-based algorithms for continuous phase shifters ($\kappa=\infty$) and one-bit phase shifters ($\kappa=1$). For both the WSR and MMF designs, the objective values stabilize within approximately $50$ outer iterations, while the equality residuals decrease below $10^{-8}$. This shows that the auxiliary equality constraints introduced by the PDD reformulation are accurately enforced.

The objective curves may exhibit non-monotonic changes in the early outer iterations. This behavior follows from the PDD update mechanism: objective improvement is emphasized in the early iterations, and feasibility is progressively enforced by tightening the penalty parameter. The MMF design typically needs more outer iterations than the WSR design because the fairness variables and average-rate constraints couple users across time slots.

The continuous phase shifter design achieves a higher objective than the one-bit design, which is consistent with the larger feasible set provided by continuous phase control. The one-bit case still reaches small equality residuals, indicating stable numerical behavior under quantized phase constraints.

\subsection{WSR Design}\label{sec:wsr_results}

\begin{figure}[!ht]
\centering
\includegraphics[width=2.35in]{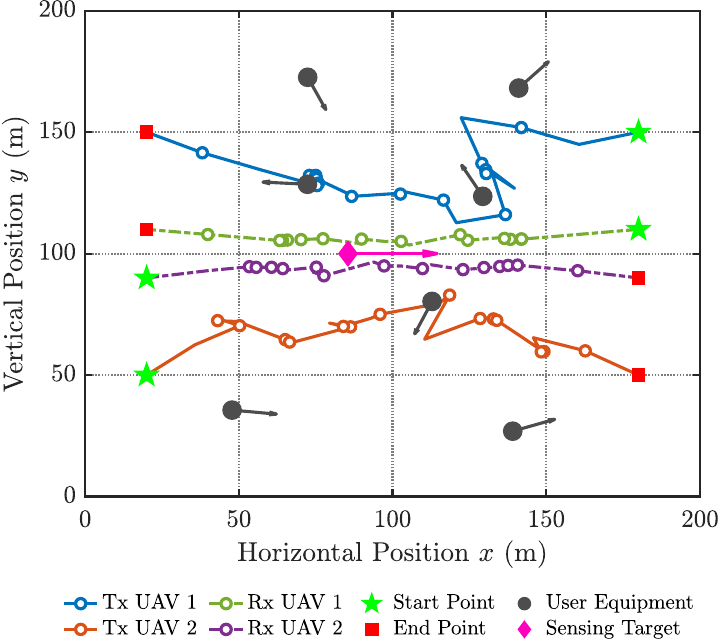}
\caption[Optimized UAV trajectories under the WSR design]{Optimized UAV trajectories under the WSR design ($N_{\mathrm{RF}}=8$, $\kappa=\infty$, $P_{m_t}=10$ dBm, and $\gamma_{\mathrm{sen}}=20$ dB).}
\label{fig_3a}
\end{figure}

Fig.~\ref{fig_3a} shows the optimized UAV trajectories under the WSR design, with markers plotted every two slots. 
The Tx UAVs move toward the user cluster near the sensing locations to improve the communication rate while maintaining favorable sensing positions. 
In contrast, the Rx UAVs remain close to the sensing locations to support multi-static echo reception. 

\begin{figure}[!ht]
\centering
\includegraphics[width=2.35in]{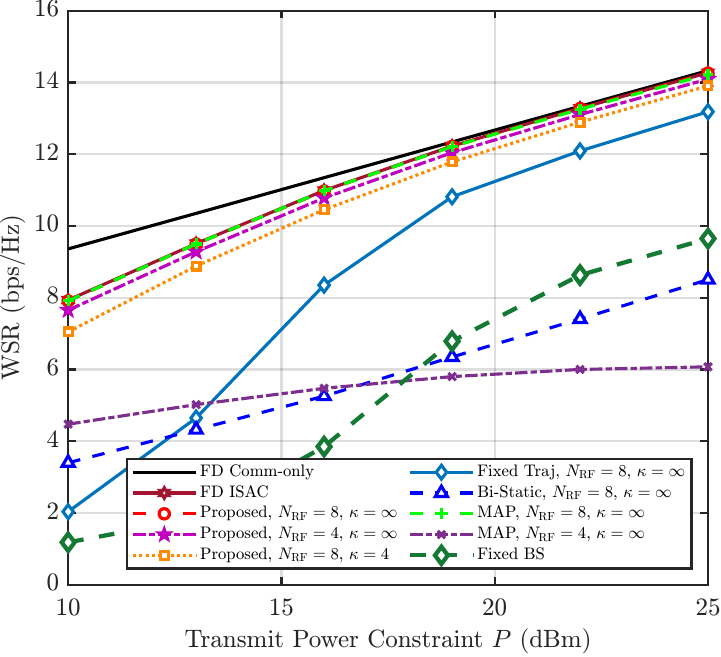}
\caption[WSR versus the transmit power budget]{WSR versus the transmit power budget $P_{m_t}$ for different schemes with $\gamma_{\mathrm{sen}}=10$ dB.}
\label{fig_4}
\end{figure}

Fig.~\ref{fig_4} presents the WSR versus the transmit power budget
$P_{m_t}$ with $\gamma_{\mathrm{sen}}=10$ dB. The proposed
continuous-phase designs with $N_{\mathrm{RF}}\in\{4,8\}$ remain
close to ``FD ISAC''. Their larger gains over “Fixed Traj” at low transmit 
power show the benefit of trajectory optimization for WSR maximization 
under the sensing requirement. In contrast, ``MAP'' with $N_{\mathrm{RF}}=4$ shows
little improvement at high power. Its widening gap to the proposed
design suggests that increasing power alone cannot compensate for
the loss of matrix approximation.

\begin{figure}[!ht]
\centering
\includegraphics[width=2.35in]{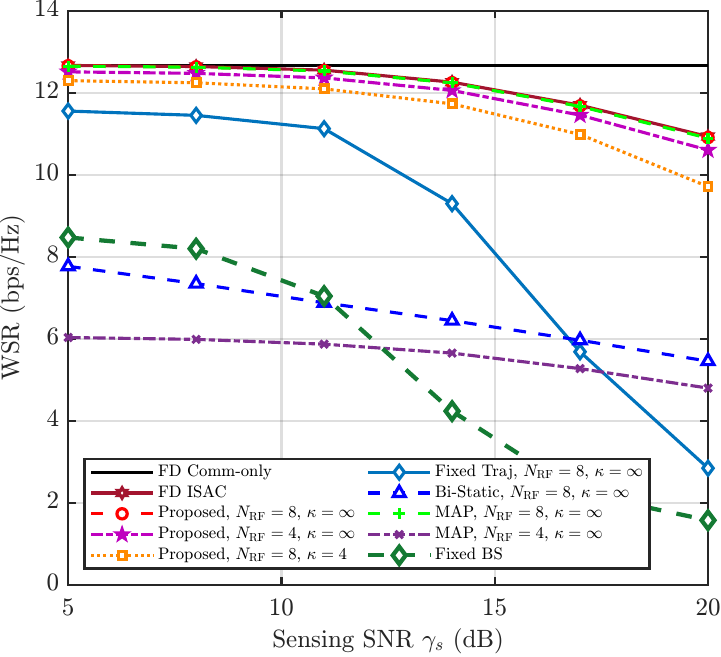}
\caption[WSR versus the sensing SNR threshold]{WSR versus the sensing SNR threshold $\gamma_{\mathrm{sen}}$ for different schemes with $P_{m_t}=20$ dBm.}
\label{fig_5}
\end{figure}

{\color{black}
Fig.~\ref{fig_5} presents the WSR versus the sensing SNR threshold
$\gamma_{\mathrm{sen}}$ with $P_{m_t}=20$ dBm. The WSR decreases
as $\gamma_{\mathrm{sen}}$ increases, except for ``FD Comm-only'',
which does not impose a sensing constraint. This illustrates the
tradeoff between communication and sensing, since a higher sensing
requirement restricts the beamforming and trajectory designs
available for communication rate maximization. The proposed
continuous-phase designs remain close to ``FD ISAC'' and suffer
less degradation than ``Fixed Traj'' and ``Fixed BS''.
The rate gain over ``Fixed Traj'' increases with $\gamma_{\mathrm{sen}}$, 
as trajectory optimization provides additional flexibility to meet the sensing requirement.
}

\begin{figure}[!ht]
\centering
\includegraphics[width=2.35in]{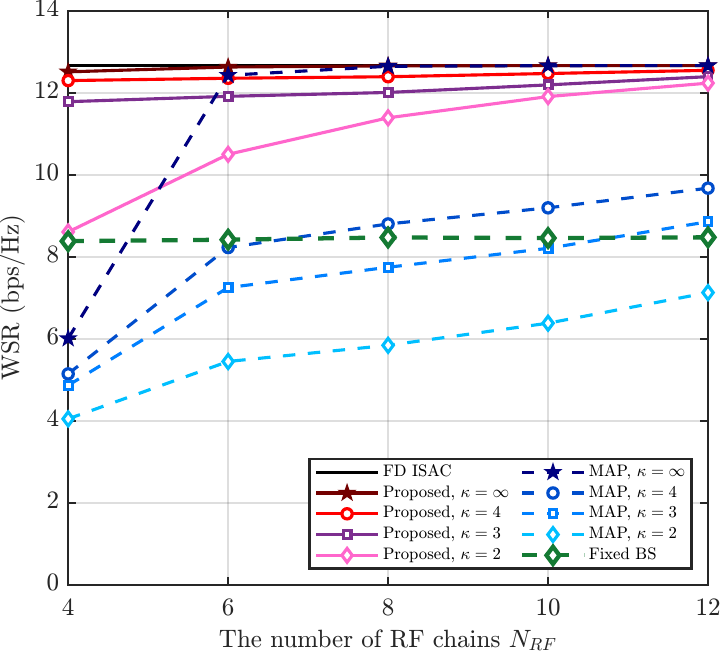}
\caption[WSR versus the number of RF chains]{\bodytextformat{WSR versus the number of RF chains $N_{\mathrm{RF}}$ for different schemes with $P_{m_t}=20$ dBm and $\gamma_{\mathrm{sen}}=5$ dB.}}
\label{fig_6}
\end{figure}

{\color{black}
Fig.~\ref{fig_6} evaluates the effects of the RF-chain number and
phase shifter resolution. The WSR increases with $N_{\mathrm{RF}}$
as more degrees of freedom become available.
The improvement is most significant for $2$-bit phase shifters,
since the limited phase resolution imposes stronger constraints on
the analog beamformer, while additional RF chains provide more
design flexibility. The proposed design outperforms ``MAP'',
especially with finite-resolution phase shifters, since ``MAP''
directly decomposes the optimized FD solution into hybrid
beamformers and therefore suffers from a larger approximation loss
under the hardware constraints.
}

\begin{figure}[!ht]
\centering
\includegraphics[width=2.35in]{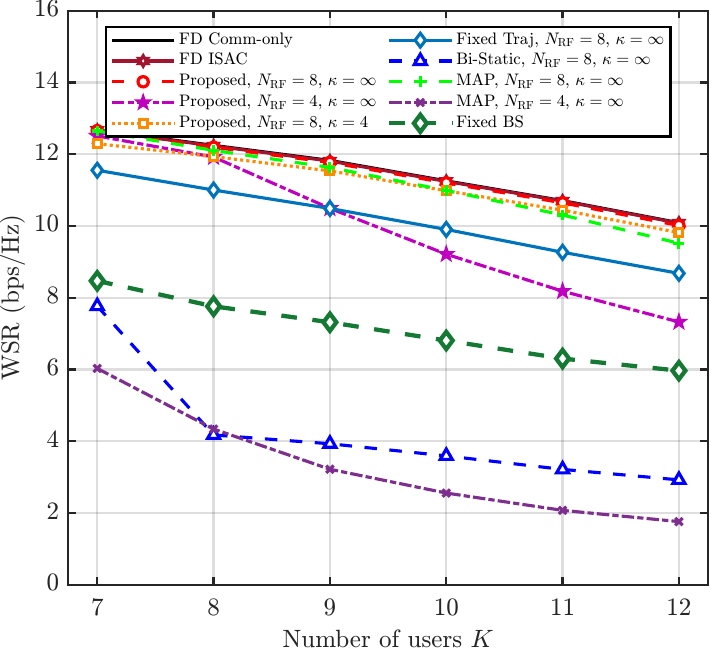}
\caption{\bodytextformat{WSR versus the number of users $K$ with $P_{m_t}=20$ dBm and $\gamma_{\mathrm{sen}}=5$ dB.}}
\label{fig:wsr_users}
\end{figure}

{\color{black}
Fig.~\ref{fig:wsr_users} shows the WSR versus the number of users
$K$. As $K$ increases, the WSR decreases, and the gap between
the proposed continuous-phase design with $N_{\mathrm{RF}}=4$
and ``FD ISAC'' widens, whereas the design with
$N_{\mathrm{RF}}=8$ remains close to the FD benchmark.
The hybrid transmit matrix has rank at most $M_tN_{\mathrm{RF}}$,
which limits the spatial degrees of freedom for multiuser
interference suppression. In particular, with $N_{\mathrm{RF}}=4$
and $K>8$, we have $M_tN_{\mathrm{RF}}<K$, leaving insufficient
degrees of freedom to suppress interference among all
$K$ users served simultaneously. 
}

\begin{figure}[!ht]
\centering
\includegraphics[width=2.35in]{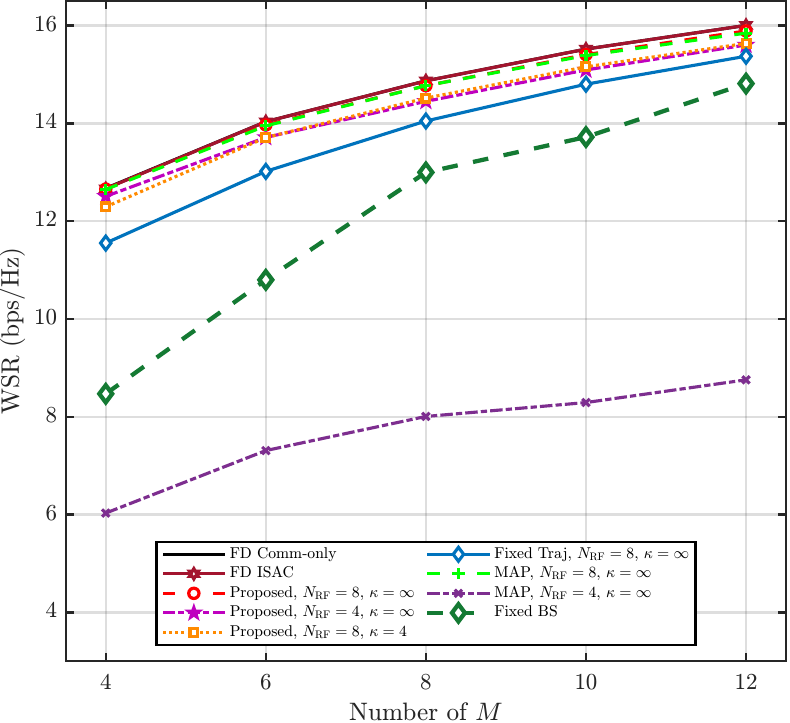}
\caption{\bodytextformat{WSR versus the number of UAVs $M$.}}
\label{fig:wsr_uavs}
\end{figure}

{\color{black}
Fig.~\ref{fig:wsr_uavs} shows the WSR versus the total number of
UAVs $M=M_t+M_r$, where $M_t=M_r=M/2$ and $K=7$. 
The WSR increases monotonically with $M$ for all schemes, since increasing $M$ provides more degrees of freedom for cooperative beamforming and additional multi-static measurements for sensing.
Throughout the considered range of $M$, the proposed hybrid designs maintain a consistently small performance gap to the FD benchmark.
}

\subsection{MMF Design}\label{sec:mmf_results}

\begin{figure}[!ht]
\centering
\includegraphics[width=2.35in]{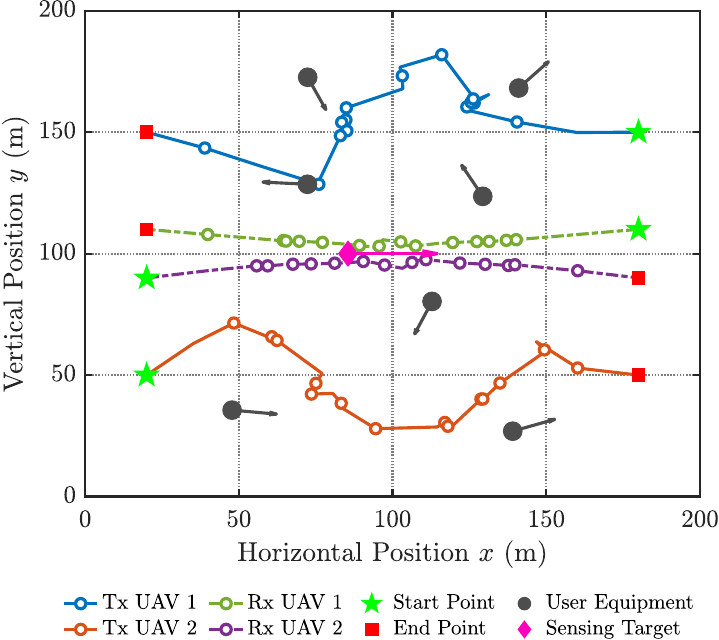}
\caption[Optimized UAV trajectories under the MMF design]{Optimized UAV trajectories under the MMF design ($N_{\mathrm{RF}}=8$, $\kappa=\infty$, $P_{m_t}=10$ dBm, and $\gamma_{\mathrm{sen}}=20$ dB).}
\label{fig_3b}
\end{figure}

Fig.~\ref{fig_3b} shows the optimized UAV trajectories under the
MMF design. Compared with the WSR design, the Tx UAVs move closer
to users with unfavorable channels, reflecting the influence of the
MMF objective, while the Rx UAVs remain near the sensing locations to satisfy the sensing SNR requirement.

\begin{figure}[!ht]
\centering
\includegraphics[width=2.35in]{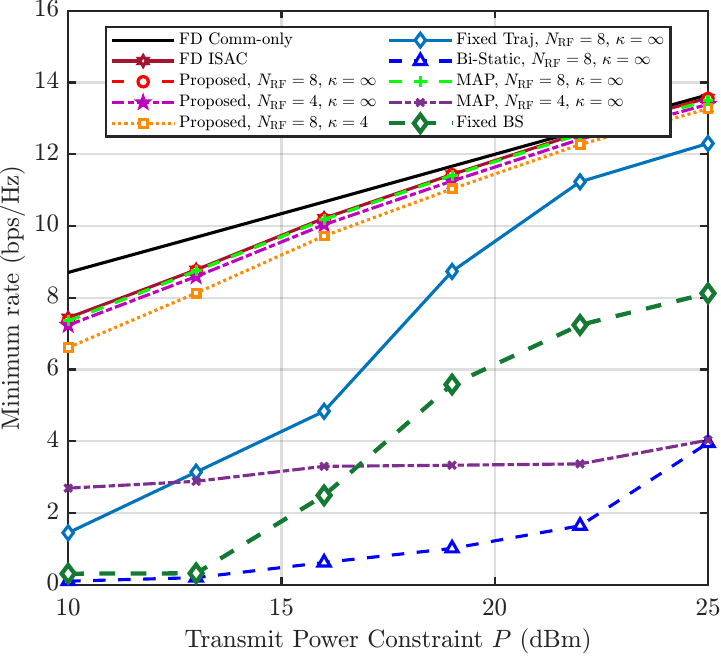}
\caption[MMF versus the transmit power budget]{MMF versus the transmit power budget $P_{m_t}$ for different schemes with $\gamma_{\mathrm{sen}}=10$ dB.}
\label{fig_7}
\end{figure}

Fig.~\ref{fig_7} presents the minimum rate versus $P_{m_t}$ with
$\gamma_{\mathrm{sen}}=10$ dB. The gap between ``FD ISAC'' and
``FD Comm-only'' decreases as $P_{m_t}$ increases, indicating
that additional transmit power mitigates the conflict between
satisfying the sensing requirement and improving the minimum rate.
The proposed continuous-phase designs with $N_{\mathrm{RF}}=4$
and $8$ remain close to ``FD ISAC''. With the proposed schemes,
the significant gain over ``Fixed Traj'' at low power illustrates
the benefit of trajectory optimization, which can reduce the
path loss experienced by users with weaker channels without
increasing the transmit power.

\begin{figure}[!ht]
\centering
\includegraphics[width=2.35in]{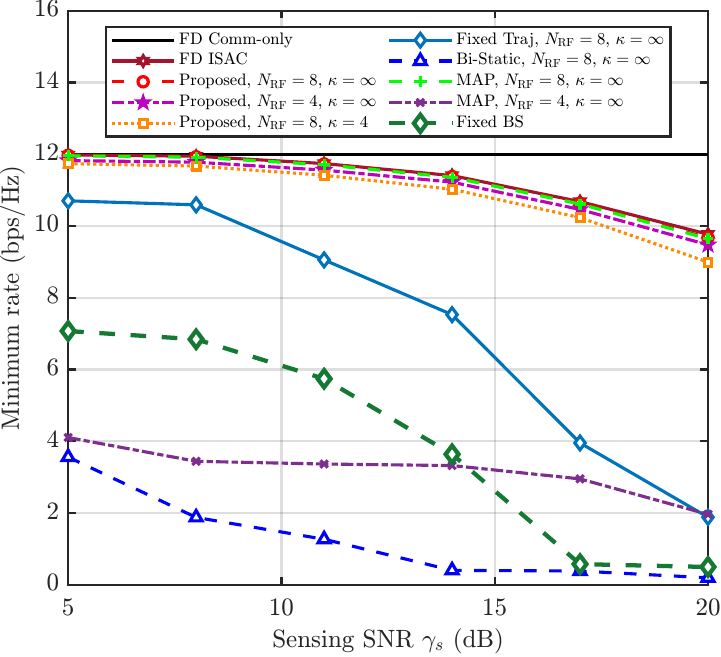}
\caption[MMF versus the sensing SNR threshold]{\bodytextformat{MMF versus the sensing SNR threshold $\gamma_{\mathrm{sen}}$ for different schemes with $P_{m_t}=20$ dBm.}}
\label{fig_8}
\end{figure}

{\color{black}
Fig.~\ref{fig_8} presents the minimum rate versus
$\gamma_{\mathrm{sen}}$ with $P_{m_t}=20$ dBm. As
$\gamma_{\mathrm{sen}}$ increases, the minimum rate of ``FD ISAC''
decreases, whereas ``FD Comm-only'' remains unchanged, illustrating
the tradeoff between sensing requirements and communication
performance. The proposed designs exhibit smaller rate losses than
``Fixed Traj'' and ``Fixed BS'', particularly at high sensing
thresholds. 
In contrast to ``Fixed Traj'', the proposed designs can improve both
communication channel gains and echo reception through joint
trajectory and beamforming optimization, thereby reducing the
minimum-rate loss under stringent sensing requirements.
}

\begin{figure}[!ht]
\centering
\includegraphics[width=2.35in]{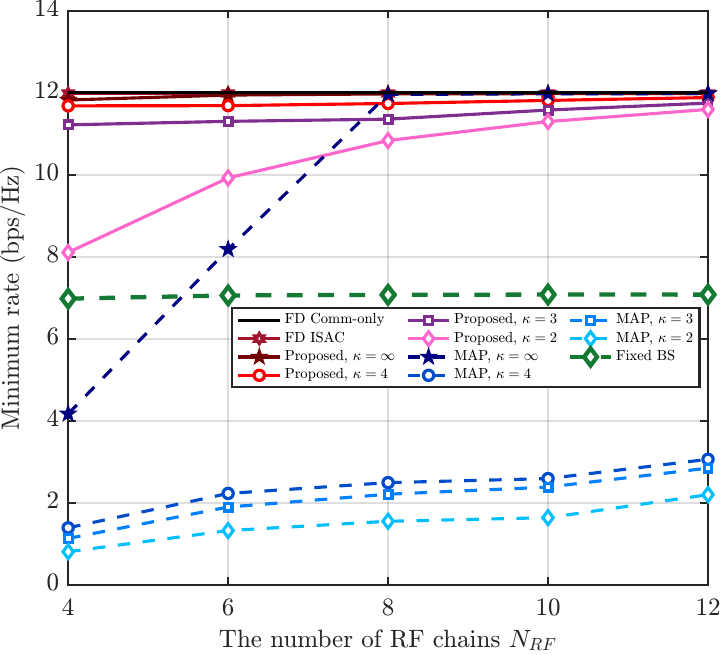}
\caption[MMF versus the number of RF chains]{\bodytextformat{MMF versus the number of RF chains $N_{\mathrm{RF}}$ for different schemes with $P_{m_t}=20$ dBm and $\gamma_{\mathrm{sen}}=5$ dB.}}
\label{fig_9}
\end{figure}

{\color{black}
Fig.~\ref{fig_9} compares the minimum rate for different RF-chain
numbers and phase shifter resolutions. Compared with the WSR
results in Fig.~\ref{fig_6}, ``MAP'' with discrete phase shifters
exhibits a larger performance loss relative to the proposed design.
Moreover, the proposed design with $3$-bit phase shifters
remains close to ``FD ISAC'' over the considered RF-chain
range, even with $N_{\mathrm{RF}}=4$. This demonstrates that
the proposed MMF design can retain most of the fully digital
performance with fewer RF chains and finite-resolution phase
shifters in the considered setting.
}

\begin{figure}[!ht]
\centering
\includegraphics[width=2.35in]{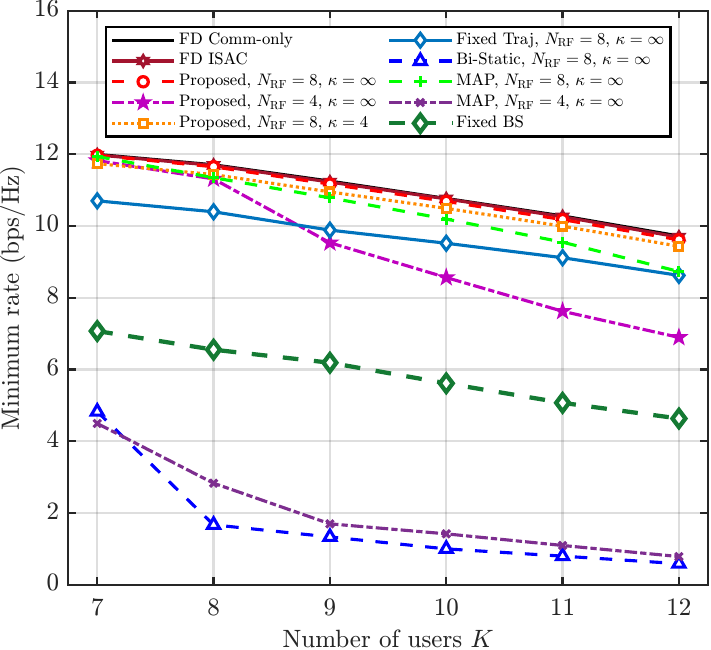}
\caption{\bodytextformat{MMF versus the number of users $K$ with $P_{m_t}=20$ dBm and $\gamma_{\mathrm{sen}}=5$ dB.}}
\label{fig:mmf_users}
\end{figure}

{\color{black}
Fig.~\ref{fig:mmf_users} shows the minimum rate versus $K$.
Similar to the WSR results in Fig.~\ref{fig:wsr_users}, the gap
between the proposed design with $N_{\mathrm{RF}}=4$ and
``FD ISAC'' increases with $K$ due to the limited spatial
degrees of freedom. With $N_{\mathrm{RF}}=8$, both the
continuous-phase and $4$-bit designs remain close to ``FD ISAC''.
For larger values of $K$, the $4$-bit design with $8$ RF chains
also outperforms the continuous-phase design with $4$ RF chains.
}

\begin{figure}[!ht]
\centering
\includegraphics[width=2.35in]{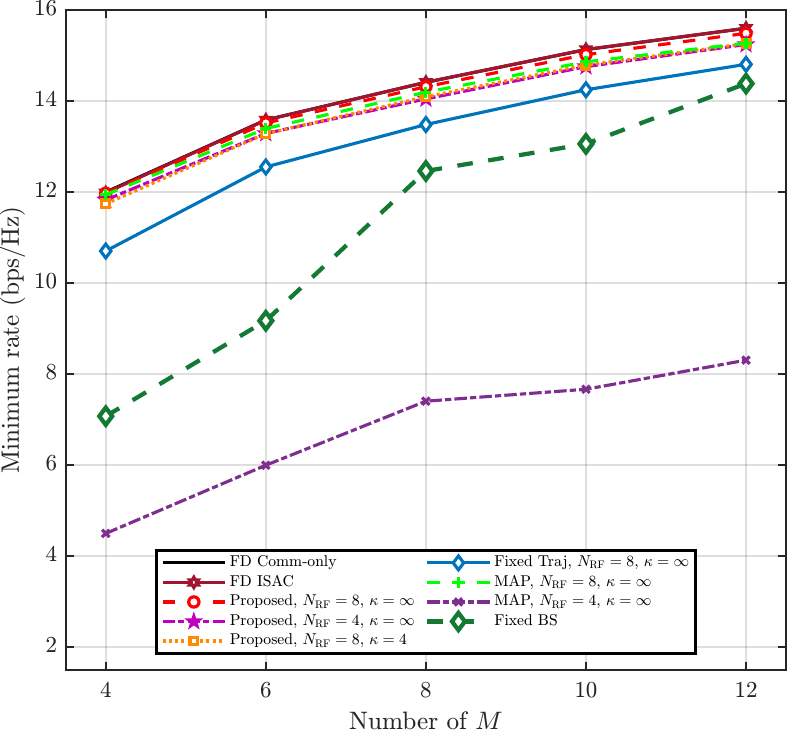}
\caption{\bodytextformat{MMF versus the number of UAVs $M$.}}
\label{fig:mmf_uavs}
\end{figure}

{\color{black}
Fig.~\ref{fig:mmf_uavs} shows the minimum rate
versus the total number of UAVs $M=M_t+M_r$, where
$M_t=M_r=M/2$ and $K=7$. The minimum user rate improves as
$M$ increases for all schemes, since additional UAVs provide more
flexibility for jointly optimizing communication and sensing
operations. Throughout the considered range, the proposed designs remain close to the FD benchmark and outperform ``Fixed
Traj'' and ``Fixed BS'', highlighting the benefit of joint trajectory
and hybrid beamforming optimization for improving user fairness.
}

\section{Conclusion}\label{sec:conclusion}
This paper investigated a low-altitude cell-free UAV-ISAC system for joint downlink communication and cooperative multi-static sensing. 
Hybrid analog--digital beamforming and UAV trajectories were jointly designed under two criteria, namely WSR and MMF, while accounting for transmit-power budgets, sensing SNR requirements, limited-RF-chain phase-shifter constraints, UAV mobility, collision avoidance, and flight-region constraints. 
By introducing suitable auxiliary variables, the coupled non-convex formulations were transformed into block-structured problems and solved using PDD-based iterative algorithms.

Simulation results showed that the proposed hybrid designs approach the FD benchmark under the considered settings while requiring fewer RF chains, and they consistently outperform representative baselines. 
The fixed-trajectory comparison confirmed that trajectory optimization reshapes both the time-varying communication channels and the multi-static sensing geometry. 
The results also showed that cooperative multi-static sensing provides additional spatial diversity under sensing-constrained operation. 
These observations demonstrate the effectiveness of the proposed designs for low-altitude cell-free UAV-ISAC networks under both continuous and discrete phase shifter settings.

However, this study focused on a setting with centralized coordination, a single point target and LoS-dominated propagation. 
\bodytextformat{Future work may extend the proposed framework to more realistic vehicular and emergency networking scenarios by considering multiple or extended targets, imperfect network state information and synchronization errors.}

\appendices
\section{Proof of Lemma~\ref{Lemma_P}}
\label{Proof_Lemma_P}
\vspace{-0.08cm}

Let $x=p_{k,k}[t]$ and
$y=\sum_{i\in\mathcal I\setminus\{k\}}|p_{k,i}[t]|^2+\sigma_k^2>0$. Then
\begin{equation}
R_k^{(c)}(\mathbf p_k[t])=\log_2\left(1+\frac{|x|^2}{y}\right).
\end{equation}
By the fractional-programming transform~\cite{8314727}, for any $\gamma\geq0$,
\begin{align}
\log_2\!\left(1+\frac{|x|^2}{y}\right)
&\geq \log_2(1+\gamma)-\gamma\log_2 e \notag\\[-0.05cm]
&\quad +(1+\gamma)\log_2 e
\frac{|x|^2}{|x|^2+y}.
\end{align}
with equality at $\gamma=|x|^2/y$. Moreover,
\begin{align}
\frac{(1+\gamma)|x|^2}{|x|^2+y}
\geq 2\Re\{u^*\sqrt{1+\gamma}x\}-|u|^2(|x|^2+y),
\end{align}
which follows from expanding
$
\left|u\sqrt{|x|^2+y}-\frac{\sqrt{1+\gamma}x}{\sqrt{|x|^2+y}}\right|^2\geq0,
$
and equality holds at $u=\sqrt{1+\gamma}x/(|x|^2+y)$.

At the local point, set
\begin{equation}
\gamma^{(\mu)}=\frac{|x^{(\mu)}|^2}{y^{(\mu)}},\quad
u^{(\mu)}=\frac{\sqrt{1+\gamma^{(\mu)}}x^{(\mu)}}{|x^{(\mu)}|^2+y^{(\mu)}}.
\end{equation}
Substituting these values and collecting constants gives
\begin{align}
R_k^{(c)}(\mathbf p_k[t])
\geq &-\frac{|x^{(\mu)}|^2}{y^{(\mu)}(y^{(\mu)}+|x^{(\mu)}|^2)\ln2}(|x|^2+y) \nonumber\\
&+2\Re\left\{\frac{(x^{(\mu)})^*}{y^{(\mu)}\ln2}x\right\}+e_k^{(\mu)}[t].
\end{align}
Finally, substituting $x=p_{k,k}[t]$ and
$y=\sum_{i\in\mathcal I\setminus\{k\}}|p_{k,i}[t]|^2+\sigma_k^2$ yields
\eqref{eq:c_coeff} and \eqref{eq:d_coeff}. Since the two transforms are tight at
$\gamma^{(\mu)}$ and $u^{(\mu)}$, the surrogate is tight at $\mathbf p_k^{(\mu)}[t]$ and has the same first-order derivative there by the envelope theorem. 
This completes the proof.

\section{Proof of Lemma~\ref{Lemma_KKT_Global}}
\label{Proof_Lemma_KKT_Global}
\vspace{-0.08cm}

Since problem~\eqref{sub:Pk_rk_convex} is a convex quadratically constrained quadratic program (QCQP) with a single inequality constraint and satisfies Slater's condition, strong duality holds. Therefore, the optimal solution can be obtained from the KKT conditions. 
Let $\zeta\geq 0$ be the Lagrange multiplier for \eqref{eq:constraint_subproblem}.
The Lagrangian is
\begin{align}
&\mathcal{L}\big(\bar r_k,\{\mathbf p_k[t]\},\zeta\big)
=
(\bar r_k-r^{(\nu,n+1)}+\rho v_k^{(\nu)})^2
\nonumber\\
&\quad
+\sum_{t=1}^{T}\sum_{i\in\mathcal I}
\left|p_{k,i}[t]-[\mathbf{\Psi}^{(\nu,n)}[t]]_{k,i}\right|^2
\nonumber\\
&\quad
+\zeta\left(
\bar r_k
-\frac{1}{T}\sum_{t=1}^{T}
\underline R_k^{(c)}
\big(\mathbf p_k[t],\mathbf p_k^{(\mu)}[t]\big)
\right).
\end{align}
Since $c_k^{(\mu)}[t]\leq 0$, the quadratic coefficient of $p_{k,i}[t]$ is $1-\zeta c_k^{(\mu)}[t]/T\geq 1$ for any $\zeta\geq 0$. Thus, for every feasible dual variable, the Lagrangian has a unique primal minimizer.

The stationarity condition with respect to $\bar r_k$ is given by
\begin{equation}
2(\bar r_k-r^{(\nu,n+1)}+\rho v_k^{(\nu)})+\zeta=0,
\end{equation}
which yields \eqref{sol:r_final_global}.
Similarly, the stationarity condition with respect to $p_{k,i}^*[t]$ leads to \eqref{sol:p_final_global}.

The denominator in \eqref{sol:p_final_global} is positive for all $\zeta\geq 0$, so the solution is well defined. Substituting \eqref{sol:r_final_global} and \eqref{sol:p_final_global} into the inequality constraint, define
\begin{equation}
\Phi(\zeta)
=
\bar r_k^\star(\zeta)
-
\frac{1}{T}\sum_{t=1}^{T}
\underline R_k^{(c)}
\big(\mathbf p_k^\star(t,\zeta),\mathbf p_k^{(\mu)}[t]\big).
\end{equation}
The complementary slackness condition gives
\begin{align}
\zeta^\star\geq 0,\\
\Phi(\zeta^\star)\leq 0,\\
\zeta^\star\Phi(\zeta^\star)=0.
\end{align}
Since the primal minimizer of the Lagrangian is unique, the dual function is differentiable.
The strict concavity of the dual function further implies that $\Phi(\zeta)$ is continuous and strictly decreasing over $\zeta\geq 0$.
Hence, $\zeta^\star=0$ if $\Phi(0)\leq 0$; otherwise, $\zeta^\star$ is the unique positive root of $\Phi(\zeta)=0$.
As $\bar r_k^\star(\zeta)\to-\infty$ when $\zeta\to\infty$, such a root can be found by bisection over $[0,\zeta_{\max}]$, where $\zeta_{\max}$ is any finite value satisfying $\Phi(\zeta_{\max})\leq 0$.
This completes the proof.

\vspace{-0.24cm}
\begingroup
\makeatletter
\let\oldthebibliography\thebibliography
\let\endoldthebibliography\endthebibliography
\renewenvironment{thebibliography}[1]{%
  \oldthebibliography{#1}%
  \setlength{\itemsep}{-0.03cm}%
  \setlength{\parsep}{0pt}%
}{\endoldthebibliography}
\makeatother
\bibliographystyle{IEEEtran}
\bibliography{reference}

@STRING{IEEE_C_GLOBECOM  = "Proc. {IEEE} Global Commun. Conf. (GLOBECOM)"}

@STRING{IEEE_C_ICC       = "Proc. {IEEE} Int. Conf. Commun. (ICC)"}

@STRING{IEEE_C_WCNC      = "Proc. {IEEE} Wireless Commun. Netw. Conf. (WCNC)"}

@STRING{IEEE_J_COML      = "{IEEE} Commun. Lett."}

@STRING{IEEE_J_JSAC      = "{IEEE} J. Sel. Areas Commun."}

@STRING{IEEE_J_JSP       = "{IEEE} J. Sel. Topics Signal Process."}

@STRING{IEEE_J_COM       = "{IEEE} Trans. Commun."}

@STRING{IEEE_J_SP        = "{IEEE} Trans. Signal Process."}

@STRING{IEEE_J_WCOM      = "{IEEE} Trans. Wireless Commun."}

@STRING{IEEE_J_VT        = "{IEEE} Trans. Veh. Technol."}

@STRING{IEEE_J_IOT       = "{IEEE} Internet Things J."}

@STRING{IEEE_J_GCN       = "{IEEE} Trans. Green Commun. Netw."}

@STRING{IEEE_M_COM       = "{IEEE} Commun. Mag."}

@STRING{IEEE_M_NET       = "{IEEE} Netw."}

@STRING{IEEE_M_COMST     = "{IEEE} Commun. Surveys Tuts."}

@STRING{IEEE_WM_COM      = "{IEEE} Wireless Commun."}

@STRING{SIAM_J_OPT       = "SIAM J. Optim."}

@ARTICLE{9737357,
  author={Liu, Fan and Cui, Yuanhao and Masouros, Christos and Xu, Jie and Han, Tony Xiao and Eldar, Yonina C. and Buzzi, Stefano},
  title={Integrated Sensing and Communications: Toward Dual-Functional Wireless Networks for {6G} and Beyond},
  journal=IEEE_J_JSAC,
  year={2022},
  volume={40},
  number={6},
  pages={1728--1767},
  doi={10.1109/JSAC.2022.3156632}
}

@ARTICLE{8869705,
  author={Saad, Walid and Bennis, Mehdi and Chen, Mingzhe},
  title={A Vision of {6G} Wireless Systems: Applications, Trends, Technologies, and Open Research Problems},
  journal=IEEE_M_NET,
  year={2020},
  volume={34},
  number={3},
  pages={134--142},
  doi={10.1109/MNET.001.1900287}
}

@ARTICLE{9606831,
  author={Cui, Yuanhao and Liu, Fan and Jing, Xiaojun and Mu, Junsheng},
  title={Integrating Sensing and Communications for Ubiquitous {IoT}: Applications, Trends, and Challenges},
  journal=IEEE_M_NET,
  year={2021},
  volume={35},
  number={5},
  pages={158--167},
  doi={10.1109/MNET.010.2100152}
}

@ARTICLE{9201513,
  author={Liu, Fan and Masouros, Christos},
  title={A Tutorial on Joint Radar and Communication Transmission for Vehicular Networks---Part {I}: Background and Fundamentals},
  journal=IEEE_J_COML,
  year={2021},
  volume={25},
  number={2},
  pages={322--326},
  doi={10.1109/LCOMM.2020.3025310}
}

@ARTICLE{9705498,
  author={Liu, An and Huang, Zhe and Li, Min and Wan, Yubo and Li, Wenrui and Han, Tony Xiao and Liu, Chenchen and Du, Rui and Tan, Danny Kai Pin and Lu, Jianmin and Shen, Yuan and Colone, Fabiola and Chetty, Kevin},
  title={A Survey on Fundamental Limits of Integrated Sensing and Communication},
  journal=IEEE_M_COMST,
  year={2022},
  volume={24},
  number={2},
  pages={994--1034},
  doi={10.1109/COMST.2022.3149272}
}

@INPROCEEDINGS{10437290,
  author={Mao, Weihao and Lu, Yang and Liu, Jingxian and Ai, Bo and Zhong, Zhangdui and Ding, Zhiguo},
  title={Beamforming Design in Cell-Free Massive {MIMO} Integrated Sensing and Communication Systems},
  booktitle=IEEE_C_GLOBECOM,
  year={2023},
  pages={546--551},
  doi={10.1109/GLOBECOM54140.2023.10437290}
}

@INPROCEEDINGS{10571110,
  author={Liu, Sifan and Liu, Rang and Lu, Zhiping and Li, Ming and Liu, Qian},
  title={Cooperative Cell-Free {ISAC} Networks: Joint {BS} Mode Selection and Beamforming Design},
  booktitle=IEEE_C_WCNC,
  year={2024},
  pages={1--6},
  doi={10.1109/WCNC57260.2024.10571110}
}

@ARTICLE{10742291,
  author={Demirhan, Umut and Alkhateeb, Ahmed},
  title={Cell-Free {ISAC} {MIMO} Systems: Joint Sensing and Communication Beamforming},
  journal=IEEE_J_COM,
  year={2025},
  volume={73},
  number={6},
  pages={4454--4468},
  doi={10.1109/TCOMM.2024.3490740}
}

@ARTICLE{10494224,
  author={Behdad, Zinat and Demir, {\"O}zlem Tu{\u g}fe and Sung, Ki Won and Bj{\"o}rnson, Emil and Cavdar, Cicek},
  title={Multi-Static Target Detection and Power Allocation for Integrated Sensing and Communication in Cell-Free Massive {MIMO}},
  journal=IEEE_J_WCOM,
  year={2024},
  volume={23},
  number={9},
  pages={11580--11596},
  doi={10.1109/TWC.2024.3383209}
}

@ARTICLE{11021440,
  author={Sun, Xiaoyu and Lin, Hao and Li, Jiamin and Zhu, Pengcheng and Wang, Dongming and Zhao, Junhui and Han, Dong and You, Xiaohu},
  title={Performance Analysis and Optimization for Network-Assisted Full-Duplex Cell-Free Multi-Static {ISAC} Systems},
  journal=IEEE_J_GCN,
  year={2026},
  volume={10},
  pages={272--288},
  doi={10.1109/TGCN.2025.3575837}
}

@ARTICLE{10529184,
  author={Jing, Xiaoye and Liu, Fan and Masouros, Christos and Zeng, Yong},
  title={{ISAC} From the Sky: {UAV} Trajectory Design for Joint Communication and Target Localization},
  journal=IEEE_J_WCOM,
  year={2024},
  volume={23},
  number={10},
  pages={12857--12872},
  doi={10.1109/TWC.2024.3396571}
}

@ARTICLE{10602493,
  author={Zhang, Ruizhi and Zhang, Ying and Tang, Rui and Zhao, Huapeng and Xiao, Qing and Wang, Chenye},
  title={A Joint {UAV} Trajectory, User Association, and Beamforming Design Strategy for Multi-{UAV}-Assisted {ISAC} Systems},
  journal=IEEE_J_IOT,
  year={2024},
  volume={11},
  number={18},
  pages={29360--29374},
  doi={10.1109/JIOT.2024.3430390}
}

@ARTICLE{11028051,
  author={Zhong, Jincheng and Wu, Jilong and Li, Yaqi and Zhang, Chenyu and Zhu, Pengcheng},
  title={Joint Beamforming Design and Trajectory Optimization for {UAV}-Enabled Cell-Free {ISAC} {MIMO} Systems},
  journal=IEEE_J_COML,
  year={2025},
  volume={29},
  number={8},
  pages={1849--1853},
  doi={10.1109/LCOMM.2025.3577697}
}

@ARTICLE{7470933,
  author={Zeng, Yong and Zhang, Rui and Lim, Teng Joon},
  title={Wireless communications with unmanned aerial vehicles: opportunities and challenges},
  journal=IEEE_M_COM,
  year={2016},
  volume={54},
  number={5},
  pages={36--42},
  doi={10.1109/MCOM.2016.7470933}
}

@ARTICLE{10839437,
  author={Zhang, Xuzhong and Xiang, Lin and Wang, Jiaheng and Zhu, Pengcheng and Ng, Derrick Wing Kwan and Gao, Xiqi},
  title={Hybrid Precoding for {mmWave} Massive {MIMO} With Finite Blocklength},
  journal=IEEE_J_COM,
  year={2025},
  volume={73},
  number={8},
  pages={6379--6395},
  doi={10.1109/TCOMM.2025.3529244}
}

@ARTICLE{8332507,
  author={Shi, Qingjiang and Hong, Mingyi},
  title={Spectral Efficiency Optimization For Millimeter Wave Multiuser {MIMO} Systems},
  journal=IEEE_J_JSP,
  year={2018},
  volume={12},
  number={3},
  pages={455--468},
  doi={10.1109/JSTSP.2018.2824246}
}

@ARTICLE{11026097,
  author={Mao, Tianhao and Yang, Jie and Liang, Le and Jin, Shi},
  title={Hybrid Beamforming Design for Bistatic Integrated Sensing and Communication Systems},
  journal=IEEE_J_COM,
  year={2025},
  volume={73},
  number={11},
  pages={10360--10376},
  doi={10.1109/TCOMM.2025.3576904}
}

@ARTICLE{10410213,
  author={Liu, Zechen and Liu, Xin and Liu, Yuemin and Leung, Victor C. M. and Durrani, Tariq S.},
  title={{UAV} Assisted Integrated Sensing and Communications for Internet of Things: 3D Trajectory Optimization and Resource Allocation},
  journal=IEEE_J_WCOM,
  year={2024},
  volume={23},
  number={8},
  pages={8654--8667},
  doi={10.1109/TWC.2024.3352985}
}

@ARTICLE{11129138,
  author={He, Boxin and Mao, Wencan and Liu, Yaxi and Huangfu, Wei and Xiao, Yu and Wang, Fangxin and Ji, Yusheng},
  title={Energy-Efficient Joint Beamforming and Trajectory Optimization for {UAV}-Enabled Integrated Sensing and Communication},
  journal=IEEE_J_COM,
  year={2025},
  volume={73},
  number={12},
  pages={13426--13440},
  doi={10.1109/TCOMM.2025.3599902}
}

@ARTICLE{10566041,
  author={Liu, Yuemin and Liu, Xin and Liu, Zechen and Yu, Yingfeng and Jia, Min and Na, Zhenyu and Durrani, Tariq S},
  title={Secure Rate Maximization for {ISAC}-{UAV} Assisted Communication Amidst Multiple Eavesdroppers},
  journal=IEEE_J_VT,
  year={2024},
  volume={73},
  number={10},
  pages={15843--15847},
  doi={10.1109/TVT.2024.3412805}
}

@INPROCEEDINGS{10622699,
  author={Flores Cabezas, Xavier A. and da Silva, Isabella W. G. and Juntti, Markku},
  title={Performance of {UAV}-based Cell-free {mMIMO} {ISAC} Networks: Tethered vs. Mobile},
  booktitle=IEEE_C_ICC,
  year={2024},
  pages={3549--3554},
  doi={10.1109/ICC51166.2024.10622699}
}

@ARTICLE{10329470,
  author={Pan, Yu and Li, Ruoguang and Da, Xinyu and Hu, Hang and Zhang, Miao and Zhai, Dong and Cumanan, Kanapathippillai and Dobre, Octavia A.},
  title={Cooperative Trajectory Planning and Resource Allocation for {UAV}-Enabled Integrated Sensing and Communication Systems},
  journal=IEEE_J_VT,
  year={2024},
  volume={73},
  number={5},
  pages={6502--6516},
  doi={10.1109/TVT.2023.3337106}
}

@ARTICLE{9120361,
  author={Shi, Qingjiang and Hong, Mingyi},
  title={Penalty Dual Decomposition Method for Nonsmooth Nonconvex Optimization---Part {I}: Algorithms and Convergence Analysis},
  journal=IEEE_J_SP,
  year={2020},
  volume={68},
  pages={4108--4122},
  doi={10.1109/TSP.2020.3001906}
}

@ARTICLE{120891009,
  author={Razaviyayn, Meisam and Hong, Mingyi and Luo, Zhi-Quan},
  title={A Unified Convergence Analysis of Block Successive Minimization Methods for Nonsmooth Optimization},
  journal=SIAM_J_OPT,
  year={2013},
  volume={23},
  number={2},
  pages={1126--1153},
  doi={10.1137/120891009}
}

@BOOK{boyd2004convex,
  author={Boyd, Stephen and Vandenberghe, Lieven},
  title={Convex Optimization},
  year={2004},
  publisher={Cambridge Univ. Press}
}

@ARTICLE{8314727,
  author={Shen, Kaiming and Yu, Wei},
  title={Fractional Programming for Communication Systems---Part {I}: Power Control and Beamforming},
  journal=IEEE_J_SP,
  year={2018},
  volume={66},
  number={10},
  pages={2616--2630},
  doi={10.1109/TSP.2018.2812733}
}

@ARTICLE{11190074,
  author={Zhang, Kexin and Xu, Yanqing and He, Ruisi and Shen, Chao and Chang, Tsung-Hui},
  title={Optimal Joint Fronthaul Compression and Beamforming Design for Networked {ISAC} Systems},
  journal=IEEE_J_SP,
  year={2025},
  volume={73},
  pages={4938--4952},
  doi={10.1109/TSP.2025.3617253}
}

@ARTICLE{li2026pinching,
  author={Li, Haochen and Zhong, Ruikang and Pan, Zhiwen and Dong, Chao and Lei, Jiayi and Liu, Yuanwei},
  title={Pinching Antenna Systems for Integrated Sensing and Communications},
  journal=IEEE_J_WCOM,
  year={2026},
  volume={25},
  pages={13416--13429},
  doi={10.1109/TWC.2026.3668822}
}

@MISC{grant2014cvx,
  author={Grant, Michael and Boyd, Stephen},
  title={{CVX}: {MATLAB} Software for Disciplined Convex Programming, Version 2.1},
  year={2014}
}

@ARTICLE{10098686,
  author={Meng, Kaitao and Wu, Qingqing and Xu, Jie and Chen, Wen and Feng, Zhiyong and Schober, Robert and Swindlehurst, A. Lee},
  journal=IEEE_WM_COM, 
  title={UAV-Enabled Integrated Sensing and Communication: Opportunities and Challenges}, 
  year={2024},
  volume={31},
  number={2},
  pages={97--104},
  doi={10.1109/MWC.131.2200442}}

@ARTICLE{10004900,
  author={Mu, Junsheng and Zhang, Ronghui and Cui, Yuanhao and Gao, Ning and Jing, Xiaojun},
  journal=IEEE_M_COM, 
  title={UAV Meets Integrated Sensing and Communication: Challenges and Future Directions}, 
  year={2023},
  volume={61},
  number={5},
  pages={62--67},
  doi={10.1109/MCOM.008.2200510}}

@article{chen2026joint,
  title={Joint Hybrid Beamforming and Trajectory Design for Multi-{UAV}-Enabled Cell-Free Multi-Static {ISAC}},
  author={Chaoran, Chen and Yuhao, Zhang and Zhiwen, Pan and Nan, Liu},
  journal={arXiv preprint arXiv:2604.24600},
  year={2026}
}

@ARTICLE{11363235,
  author={Wang, Bowen and Li, Hongyu and Liu, Fan and Cheng, Ziyang and Shen, Shanpu},
  journal=IEEE_J_COM,
  title={Distributed Hybrid Beamforming Design for Cooperative Cell-Free Integrated Sensing and Communication Networks},
  year={2026},
  volume={74},
  pages={4203--4219},
  doi={10.1109/TCOMM.2026.3657393}
}

@ARTICLE{11080236,
  author={Yuan, Minghao and He, Dongxuan and Yin, Hao and Wang, Hua and Liu, Fan and Wang, Zhaocheng and Quek, Tony Q. S.},
  journal=IEEE_J_WCOM,
  title={Hybrid Beamforming for {mmWave} Integrated Sensing and Communication With Multi-Static Cooperative Localization},
  year={2026},
  volume={25},
  pages={771--786},
  doi={10.1109/TWC.2025.3586741}
}

@article{TVTrevLyu2023,
 author={Zhonghao Lyu and Guangxu Zhu and Jie Xu},
 title={Joint Maneuver and Beamforming Design for {UAV}-Enabled Integrated Sensing and Communication},
 journal=IEEE_J_WCOM, year={2023}, volume={22}, number={4}, pages={2424--2440},
 doi={10.1109/TWC.2022.3211533}, url={https://arxiv.org/abs/2110.02857}}

@article{TVTrevLi2024,
 author={Peng Li and Chunlian An and Mingdong Lei},
 title={Max--min fairness beamforming design for {UAV}-enabled integrated sensing and communication},
 journal={Electronics Letters}, year={2024}, volume={60}, number={11}, pages={e13238},
 doi={10.1049/ell2.13238}}

@article{TVTrevMeng2023,
 author={Kaitao Meng and Qingqing Wu and Shaodan Ma and Wen Chen and Kunlun Wang and Jun Li},
 title={Throughput Maximization for {UAV}-Enabled Integrated Periodic Sensing and Communication},
 journal=IEEE_J_WCOM, year={2023}, volume={22}, number={1}, pages={671--687},
 doi={10.1109/TWC.2022.3197623}, url={https://arxiv.org/abs/2203.06358}}

@inproceedings{TVTrevBehdad2022,
 author={Zinat Behdad and {\"O}zlem Tu{\u g}fe Demir and Ki Won Sung and Emil Bj{\"o}rnson and Cicek Cavdar},
 title={Power Allocation for Joint Communication and Sensing in Cell-Free Massive {MIMO}},
 booktitle={Proceedings of the IEEE Global Communications Conference (GLOBECOM)}, year={2022}, pages={4081--4086},
 doi={10.1109/GLOBECOM48099.2022.10000730}, url={https://arxiv.org/abs/2209.01864}}

@article{TVTrevLyu2026,
 author={Zhonghao Lyu and Yulan Gao and Junting Chen and Hongyang Du and Jie Xu and Kaibin Huang and Dong In Kim},
 title={Empowering Intelligent Low-Altitude Economy With Large {AI} Model Deployment},
 journal=IEEE_WM_COM, year={2026}, volume={33}, number={1}, pages={64--72},
 doi={10.1109/MWC.2025.3631765}, url={https://arxiv.org/abs/2505.22343}}

@misc{TVTrevDu2025,
  author={Du, Yanan and Xu, Sai and Chauhan, Jagmohan},
  title={A Graph-Based Hybrid Beamforming Framework for {MIMO} Cell-Free {ISAC} Networks},
  howpublished={arXiv preprint arXiv:2509.25385},
  year={2025},
  doi={10.48550/arXiv.2509.25385}
}

@article{TVTrevAgrawal2026,
  author={Agrawal, Bhavana and Katwe, Mayur V. and Sun, Shu and Singh, Rohit and Dev, Kapal and Alexandropoulos, George C.},
  title={Energy-Aware Joint Trajectory and Hybrid Beamforming Design for {UAV}-Aided Near-Field {ISAC} with Deep Reinforcement Learning},
  journal=IEEE_J_VT,
  year={2026},
  note={Accepted for publication},
  doi={10.1109/TVT.2026.3725934}
}

\endgroup

\end{document}